%% file: main.tex
\documentclass[aps,prl,reprint,superscriptaddress,amsmath,amssymb,nofootinbib,floatfix]{revtex4-2}
\usepackage[T1]{fontenc}
\usepackage{newtxtext,newtxmath}
\usepackage{graphicx,booktabs,multirow,xcolor,microtype}
\usepackage{tikz}
\usetikzlibrary{arrows.meta,plotmarks}
\definecolor{plotsea}{HTML}{006C73}
\definecolor{rust}{HTML}{B7441B}
\definecolor{ink}{HTML}{182B40}
\definecolor{rulegray}{HTML}{C8D1D8}
\tikzset{plot/.style={x=1pt,y=1pt,font=\fontsize{8.6}{9.5}\selectfont,
 every node/.style={text=ink,inner sep=1.2pt},line cap=round,line join=round}}
\definecolor{sea}{HTML}{006569}
\usepackage[colorlinks=true,linkcolor=sea,citecolor=sea,urlcolor=sea,
 pdftitle={1d bootstrap is all you need},
 pdfauthor={Dalimil Mazáč and Zechuan Zheng}]{hyperref}
\newcommand{\T}{\mathcal{T}}
\newcommand{\Z}{\mathbb Z}
\newcommand{\PF}{\mathrm{PF}_5}
\newcommand{\gap}{\Delta_{\rm gap}}
\newcommand{\head}[1]{\par\smallskip\noindent\textbf{\boldmath #1.}---}
\newcommand{\subhead}[1]{\par\smallskip\noindent\textit{#1.}---}
\begin{document}

\title{1d bootstrap is all you need}
\author{Dalimil Mazáč}
\affiliation{Institut de Physique Théorique, CEA Paris-Saclay, CNRS, Université Paris-Saclay, 91191 Gif-sur-Yvette Cedex, France}
\affiliation{Institut des Hautes Études Scientifiques, 91440 Bures-sur-Yvette, France}
\author{Zechuan Zheng}
\affiliation{Perimeter Institute for Theoretical Physics, 31 Caroline Street North,
  Waterloo, Ontario N2L 2Y5, Canada}
\begin{abstract}
We use 1d Virasoro bootstrap to isolate seventeen new candidate compact unitary 2d CFTs at ten central charges between $1$ and $1.21$. None of the theories appear to have any Virasoro primary conserved currents. The smallest achieved central charge, $c\approx 1.1175253$, lies below the smallest known RCFT value above $1$. The discovery algorithm is based on the conjecture that every solution of full Virasoro crossing on a line is the algebra of operators on a conformal boundary condition. Aided heavily by AI models, we perform a systematic search for solutions of truncated mixed-correlator 1d Virasoro crossing. The search isolates individual central charges and determines boundary scaling dimensions and structure constants. We then use disk and annulus sewing to construct the bulk CFT data from the boundary data. The bulk is automatically crossing symmetric and modular invariant to high precision. Although we impose no internal symmetry in the initial bootstrap search, the numerical data allow us to infer the symmetry of each theory, as well as how the theories map to each other under gauging. At the lowest $c$, we find strong evidence for self-duality with Ising fusion rules. We propose two renormalization group flows to this theory from the five-state parafermion and its orbifold at $c=8/7$. We identify candidate lattice realizations for some of the theories. Tensor network renormalization closely reproduces the light operator spectra. We bootstrap hundreds of boundary conditions of the new theories, and use the data to conjecture that the number of elementary boundary conditions with \(g\)-function below \(G\) in any compact unitary pure Virasoro CFT with $c>1$ satisfies $N(G)\sim 12\pi^2 (c-1) G^2$ as $G\rightarrow\infty$.
\end{abstract}
\maketitle
\nocite{BPZ,FQS,CIZ,PasquierTorus,Ginsparg,Eberhardt,GannonRayhaun}

\onecolumngrid
\begingroup
\makeatletter\def\@captype{figure}\makeatother
\noindent\begin{minipage}{\textwidth}
\centering\includegraphics[width=\linewidth]{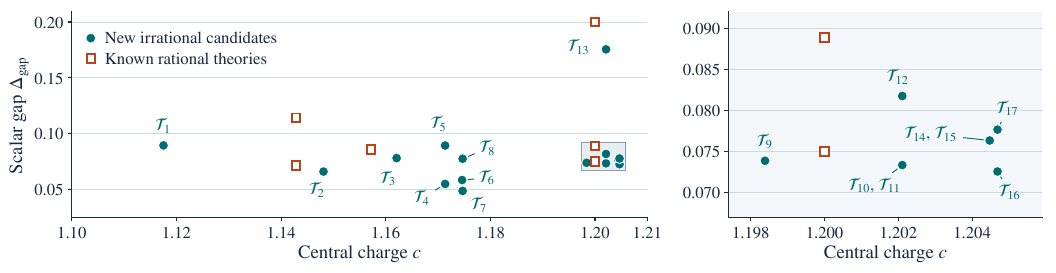}
\caption{\label{fig:gaps}Central charges and spectral gaps of the seventeen candidate pure Virasoro CFTs $\mathcal{T}_1,\,\ldots,\,\mathcal{T}_{17}$, shown together with the known rational theories in the same region~\cite{ZF,JiangWang,Coset,Gepner,Bajnok,Zheng,QFTZoo,Supplement}. Two pairs overlap even in the enlargement on the right.}
\end{minipage}\par
\endgroup
\medskip
\twocolumngrid

\head{Introduction}%
In this article, we consider unitary 2d CFTs with central charge $c_L=c_R=c>1$. We focus on compact bosonic theories --  CFTs whose Hilbert space on $S^1$ has a unique vacuum, a discrete spectrum of scaling dimensions and integer spins. For $c\leq1$, the classification of such theories is well understood~\cite{BPZ,FQS,CIZ,PasquierTorus,Ginsparg,Eberhardt,GannonRayhaun}. For $c>1$, a classification is currently out of reach.

All CFTs of this kind have infinitely many Virasoro primary operators~\cite{Cardy:1986ie}. Certain special examples are exactly solvable, in which case they exhibit additional holomorphic currents. However, it is expected that a generic example has no Virasoro primary conserved currents at all. Such \emph{pure Virasoro CFTs} presumably have an irregular spectrum of transcendental scaling dimensions, defying exact solvability. They form a potential stepping stone from solvable models towards higher-$d$ CFTs. In spite of their supposed genericity, it is currently an open problem whether any such theory conclusively exists.

Pure Virasoro CFTs can be studied abstractly. For a positive twist gap, Virasoro four-point crossing and modular invariance predict universal features of the large-spin spectrum~\cite{KusukiLightcone,VMFT,Lightcone,TwistAccumulation,PalQiao,PalQiaoRees}. Additionally, we expect a form of the eigenstate thermalization hypothesis (ETH)~\cite{Deutsch,Srednicki,ETHCFT,Czero} and random matrix universality~\cite{BGS,Haehl,DiUbaldo,CatRMT}. Concrete examples of pure Virasoro CFTs would be invaluable for testing these predictions and furthering our intuition.

Plausible constructions arise from coupling rational CFTs~\cite{PujolPotts,SimonCoupled,LewisSimon,CoupledWD}.
In certain perturbative limits of families of coupled minimal models, all extra conserved currents likely acquire anomalous dimensions~\cite{AntunesBehan,AntunesBehanII,AntunesSuchel,AGL}. Lattice candidates include coupled anyon chains~\cite{AntunesRong} and coupled Potts models~\cite{Dotsenko,JacobsenPotts,PottsUniversality,ReplicaPotts,KPV}.

The numerical bootstrap~\cite{RRTV,RychkovVichi,PolandRychkovVichi,RychkovSu} provides opportunities to search for pure Virasoro CFTs systematically, without the need for a UV realization. In particular, the modular bootstrap~\cite{Hellerman,FriedanKeller,CLY,FitzpatrickLi} allows searches with prescribed noninvertible symmetries~\cite{LinShaoNI,Ferragatta}.
Just above $c=1$, modular invariance~\cite{BFLT,FRvR,BLLT} and four-point crossing~\cite{CKLY,Besken,Poland,Nakayama,KPV} strongly constrain the gap.

In order to systematically search for genuine Virasoro CFTs, one should ideally impose a complete set of bootstrap constraints. It is known that a complete set consists of the consistency of all bulk four-point functions at genus zero and all one-point functions at genus one~\cite{SonodaII,Moore-Seiberg}. However, this choice is not unique, and more economical options may exist.

In this article, we provide numerical evidence that a much simpler bootstrap problem is also complete: the consistency of all four-point functions on any single conformal boundary condition! This vast reduction of complexity allows us to discover seventeen new candidate pure Virasoro CFTs, shown in Figure~\ref{fig:gaps}.

\head{Main idea}%
Consider a conformal boundary condition of a bulk 2d CFT. It preserves a single Virasoro algebra. Its boundary scaling dimensions $h_i$ and boundary structure constants $c_{ijk}$ satisfy Virasoro four-point crossing in 1d for all quadruples of external primaries. Furthermore, the bulk spectrum, bulk structure constants, and bulk-to-boundary OPE coefficients can all be uniquely recovered from $h_i$ and $c_{ijk}$ of any single boundary condition using sewing constraints on surfaces with boundaries~\cite{CardyLewellen,Lewellen,Jafferis,Mazac}.

Given this boundary$\rightarrow$bulk reconstruction, it is natural (if bold) to conjecture that any set of boundary scaling dimensions and structure constants satisfying full 1d Virasoro four-point crossing gives rise to a 2d CFT consistent on any surface. This possibility was raised in~\cite{Jafferis}, see also Refs.~\cite{Brehm,Cheng}. A precise form of this statement appears as Conjecture 3.1 in~\cite{Mazac}. The analogous statement is a theorem in RCFT~\cite{FRS,RunkelD,FFRS,KongRunkel}.\footnote{For the bootstrap of compact hyperbolic surfaces~\cite{BonifacioManifolds,KMP,BonifacioSurfaces}, a similar completeness theorem was proved in~\cite{Adve}.}

Let us assume this conjecture holds. In order to completely classify 2d CFTs, it is then sufficient to classify solutions of 1d Virasoro crossing, and check which of them produce the same bulk. In the language of~\cite{Mazac}, 2d CFTs consistent at all genera are in one-to-one correspondence with Morita equivalence classes of quantum boundary spaces.

Our results provide concrete numerical evidence that this picture is correct. We systematically search for solutions of 1d Virasoro crossing for an increasing set of four-point functions~\cite{MixedIsing,MixedON,PrecisionIslands}. We demonstrate that this procedure alone determines both the central charges and the boundary spectra and structure constants. We then reconstruct the bulk via sewing constraints. Remarkably, the resulting candidate bulk data automatically satisfy crossing symmetry and modular invariance to high precision. In other words, our results indicate that 1d crossing symmetry implies 2d crossing symmetry and modular invariance.

We did not impose any internal symmetry in the initial bootstrap search. Nevertheless, the numerical data of most of our candidates show clear signs of internal symmetries, both invertible and noninvertible. In particular, patterns of nearly vanishing structure constants reveal symmetry selection rules. Further evidence for noninvertible symmetries comes from ratios of boundary $g$-functions which agree to high precision with the expected quantum dimensions of topological lines.

Once identified, these selection rules can be imposed as exact constraints in subsequent fits. By simultaneously solving a large system of truncated bootstrap equations, we obtain highly accurate predictions for scaling dimensions, structure constants and bulk-to-boundary OPE coefficients. We describe the numerical algorithm in Appendix~\ref{app:algorithm}.

\begin{table}[!t]
\caption{\label{tab:summary}Central charges, the first two scalar dimensions, and proposed symmetries of the seventeen theories. ``Ising'' denotes a proposed noninvertible symmetry whose topological lines obey the Ising fusion rules of Eq.~\eqref{eq:ising}. The last column gives the proposed $\Z_2$ orbifold. The symmetry is extracted from the bootstrapped data rather than imposed a priori. We order by $c$, then by scalar gap~\cite{Supplement}.}
\centering\fontsize{8.6}{10.1}\selectfont
\setlength{\tabcolsep}{1.6pt}
\begin{tabular*}{\columnwidth}{@{\extracolsep{\fill}}lccccc@{}}
\toprule
CFT & $c$ & $\Delta_1$ & $\Delta_2$ & Symmetry & $/\Z_2$\\
\midrule
$\T_1$ & 1.11752526 & 0.089471 & 0.129604 & Ising & $\T_1$ \\
\specialrule{0.25pt}{0.7pt}{0.7pt}
$\T_2$ & 1.14810343 & 0.065970 & 0.116075 & Trivial & --- \\
\specialrule{0.25pt}{0.7pt}{0.7pt}
$\T_3$ & 1.16207792 & 0.078077 & 0.105416 & $\mathrm{SO}(3)_7$ & --- \\
\specialrule{0.25pt}{0.7pt}{0.7pt}
$\T_4$ & \multirow{2}{*}{1.17135450} & 0.054912 & 0.089325 & $\Z_2$ & $\T_5$ \\
$\T_5$ & & 0.089325 & 0.100381 & $\Z_2$ & $\T_4$ \\
\specialrule{0.25pt}{0.7pt}{0.7pt}
$\T_6$ & 1.17460103 & 0.058419 & 0.098604 & Trivial & --- \\
\specialrule{0.25pt}{0.7pt}{0.7pt}
$\T_7$ & \multirow{2}{*}{1.1746940} & 0.048661 & 0.077480 & $\Z_2$ & $\T_8$ \\
$\T_8$ & & 0.077483 & 0.111082 & $\Z_2$ & $\T_7$ \\
\specialrule{0.25pt}{0.7pt}{0.7pt}
$\T_9$ & 1.19838669 & 0.073883 & 0.092439 & Trivial & --- \\
\specialrule{0.25pt}{0.7pt}{0.7pt}
$\T_{10}$ & \multirow{4}{*}{1.202106} & 0.073355 & 0.127879 & $\mathrm{Rep}(S_3)$ & $\T_{13}$ \\
$\T_{11}$ & & 0.073363 & 0.081776 & $\mathrm{Rep}(S_3)$ & $\T_{12}$ \\
$\T_{12}$ & & 0.081774 & 0.081776 & $S_3$ & $\T_{11}$ \\
$\T_{13}$ & & 0.175518 & 0.214806 & $S_3$ & $\T_{10}$ \\
\specialrule{0.25pt}{0.7pt}{0.7pt}
$\T_{14}$ & \multirow{2}{*}{1.20447554} & 0.076357 & 0.119411 & Ising & $\T_{14}$ \\
$\T_{15}$ & & 0.076357 & 0.097081 & Ising & $\T_{15}$ \\
\specialrule{0.25pt}{0.7pt}{0.7pt}
$\T_{16}$ & \multirow{2}{*}{1.20468654} & 0.072580 & 0.096524 & $\Z_2$ & $\T_{17}$ \\
$\T_{17}$ & & 0.077678 & 0.096524 & $\Z_2$ & $\T_{16}$ \\
\bottomrule
\end{tabular*}
\end{table}

\begin{figure}[t]
\centering\includegraphics[width=\columnwidth]{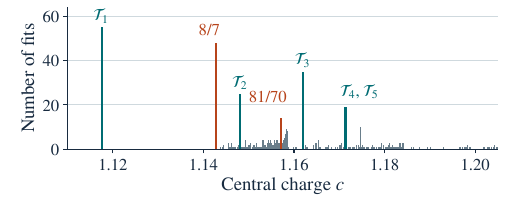}
\caption{\label{fig:discovery}Central charges from crossing on a line, in bins of width $10^{-4}$. Of $32\times4096$ random starts, 678 gave stable fits, 571 in the range shown.}
\end{figure}

\head{Seventeen theories}%
Figure~\ref{fig:discovery} shows the distribution of central charges obtained in one of our 1d bootstrap searches. We recognize two of the most pronounced peaks at $c=8/7$ and $81/70$ as the central charges of known RCFTs. It is rather striking that the highest peak occurs at $c\simeq1.1175253$, below the smallest known RCFT value above $c=1$.

Table~\ref{tab:summary} summarizes our results for the seventeen new candidate CFTs. We find ten distinct values of $c$. In order to decide whether two solutions of 1d crossing at the same $c$ describe boundaries of the same theory, we compare the spectra of bulk Virasoro primaries. As we will see, in some cases even the knowledge of both $c$ and the scalar gap does not suffice to distinguish two theories.

We find no evidence of Virasoro primary conserved currents in any of the seventeen theories. For $\T_1$, we are confident in their absence up to spin 20. Interestingly, in all seventeen cases our data are consistent with the hypothesis that the twist gap saturates the universal upper bound $(c-1)/12$~\cite{CLY,Lightcone,TwistAccumulation}.

Let us now discuss some of the theories in more detail.

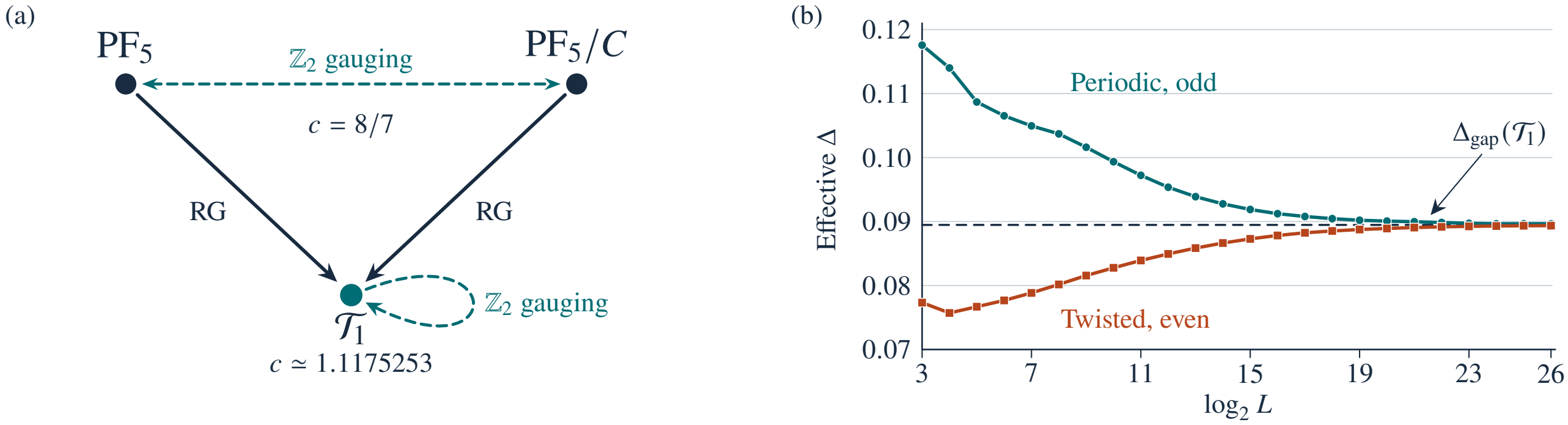
\begin{figure*}[t]
\centering\resizebox{.95\textwidth}{!}{\input{figures/flows-v2}}
\caption{\label{fig:flows}(a) Proposed RG flows. Gauging charge conjugation $C$ interchanges the UV theories and fixes the IR theory.
(b) Order and disorder dimensions approach the bootstrap gap from opposite sides. We use projected tensor network renormalization (TNR) at bond dimension 28, retuning with the periodic vacuum energy as the circumference $L$ increases.}
\end{figure*}

\subhead{Theory $\T_1$ with $c\simeq1.1175253$}%
We find eleven relevant bulk scalars in this theory (see Table~\ref{tab:bulk}). So far, we have identified 45 elementary boundary conditions. We organize the latter into triples $(A_i^+,A_i^-,A_i^0)$, in order of increasing $g(A_i^+)$. Table~\ref{tab:ends} shows the first five triples. Only $A_1^\pm$, $A_1^0$ and $A_2^\pm$ are stable, i.e.\ they have no relevant boundary operators other than the identity.

The first hint of an internal $\Z_2$ symmetry came from $A_1^0$. Denoting the two lightest nontrivial boundary primaries by $\phi_1$ and $\phi_2$, we found
\begin{equation}
 \begin{split}
 c_{111}&\simeq-4.3\times10^{-10},\qquad c_{112}\simeq 1.66514,\\
 c_{122}&\simeq\phantom{-}3.9\times10^{-10},\qquad c_{222}\simeq-0.49646.
 \end{split}
 \label{eq:zeros}
\end{equation}
The structure constants involving an odd number of $\phi_1$'s appear to vanish. Since both fields are even under parity, we are led to conjecture an internal $\Z_2$ symmetry $\eta$ under which $\phi_1$ is odd and $\phi_2$ is even. Our notation for the boundary conditions reflects the proposed action of $\eta$, which fixes $A_i^0$ and interchanges $A_i^+$ and $A_i^-$.

What happens if we gauge $\eta$? Of the eleven relevant bulk scalars, six are even and five are odd. Gauging preserves the six even scalars and replaces the five odd ones by scalars from the twisted sector~\cite{Bhardwaj,Chang,LinShao}. We determine the latter by inserting an $\eta$ line running from the center of the disk to the boundary $A_1^0$. Remarkably, the dimensions of the five relevant scalars in the invariant twisted sector agree with those of the five original $\eta$-odd scalars, to within $10^{-8}$.

This strongly suggests that $\T_1$ is its own $\Z_2$ orbifold. We propose that the corresponding duality line $N$ and $\eta$ satisfy the Ising fusion rules~\cite{LinShaoNI}
\begin{equation}
 \eta^2=1,\qquad \eta N=N\eta=N,\qquad N^2=1+\eta .
 \label{eq:ising}
\end{equation}
We propose that $N$ acts within each triple of elementary branes as $NA_i^\pm=A_i^0$ and $NA_i^0=A_i^+\oplus A_i^-$. In particular, $N$ maps the stable branes $A_2^\pm$ to the unstable brane $A_2^0$. Since the quantum dimension of $N$ is $\sqrt2$, we should have $g(A_i^0)=\sqrt2\,g(A_i^\pm)$. Indeed, before imposing the existence of $N$, we find
\begin{equation}
 \frac{g(A_1^0)}{g(A_1^+)}\simeq1.41421353,\qquad
 \frac{g(A_2^0)}{g(A_2^+)}\simeq1.41421360.
\end{equation}
There is a further test involving only bulk operators. Of the 56 structure constants among the six even relevant scalars, our proposed action of $N$ predicts that 28 should vanish. All 28 are smaller than $8\times10^{-9}$ in absolute value, whereas the other 28 are larger than $0.012$~\cite{Supplement}.

The proximity of $c$ to $8/7$ suggests looking for an RG flow from the five-state parafermion CFT $\PF$ to $\T_1$. We propose that charge conjugation $C$ of $\PF$ flows to $\eta$. If so, gauging $C$ along the flow gives a second flow, from $\PF/C$ to $\T_1/\Z_2$. By self-duality, the two flows should thus end at the same CFT (Figure~\ref{fig:flows}a).

We find evidence for this proposal in conformal perturbation theory~\cite{GKS}. We perturb $\PF$ by the second thermal operator and the real parafermion bilinear, both even under $C$. Including all seven even relevant couplings, we find a fixed point with six even and five odd relevant directions, precisely as in $\T_1$.

\subhead{Theory $\T_2$ with $c\simeq1.1481034$}%
This is the first of our candidates for which we see no evidence of any nontrivial internal symmetry. The other two are $\T_6$ and $\T_9$. In $\T_2$ we find thirteen relevant scalars, all of distinct dimensions. Thus an ordinary internal symmetry can at most change the sign of each of them. Since all thirteen have nonvanishing three-point functions with themselves, even this possibility is ruled out.

Whereas $\T_1$ lies just below the five-state parafermion, $\T_2$ lies just above it. We conjecture that perturbing $\T_2$ by the scalar of dimension $1.81967$ and tuning the other relevant couplings gives rise to an RG flow to $\PF/C$. At cubic order in conformal perturbation theory, the four lightest scalar dimensions at the putative IR fixed point agree with those of $\PF/C$ to within $0.003$. However, the calculation with thirteen couplings accounts for only about $40\%$ of the expected decrease in $c$~\cite{Supplement}. We thus regard this flow as more tentative than the two flows to $\T_1$.

\subhead{Theory $\T_3$ with $c\simeq1.1620779$}%
Here we find evidence for a large noninvertible symmetry giving rise to three distinct self-dualities. As in $\T_2$, there are thirteen relevant scalars. However, 129 of the 455 structure constants among them now appear to vanish. We can account for precisely these zeros by assigning the scalars to the four sectors of $\mathrm{SO}(3)_7$, with fusion rules given by the integer-spin sector of $\mathrm{SU}(2)_7$~\cite{Gils}. Before imposing these selection rules, all 129 forbidden structure constants were smaller than $6.9\times10^{-5}$ in absolute value, whereas the remaining 326 were larger than $7.7\times10^{-4}$. There is a unique relevant singlet, of dimension $1.16562$~\cite{Supplement}.

Let us denote the three nontrivial lines by $L,M,N$, corresponding respectively to spins $3,1,2$ of $\mathrm{SU}(2)_7$. All three are noninvertible. The generating line $L$ has quantum dimension $2\cos(\pi/9)=1.879385\ldots$. Indeed, we find two pairs of boundary conditions whose $g$-functions have ratios $1.879386$ and $1.879384$.

Which lines can we gauge in $\T_3$? Recall that in $\T_1$ we gauge the $\Z_2$ symmetry generated by $\eta$. The corresponding gauging algebra is $1+\eta=N^2$, where $N$ is the duality line. In $\T_3$, we find three analogous possibilities.
\begin{equation}
 \begin{split}
 L^2&=1+M,\qquad M^2=1+M+N,\\
 N^2&=1+L+M+N .
 \end{split}
\end{equation}
If the proposed lines exist, we can gauge any of the three sums on the right. To see why, let $X$ be any one of $L,M,N$. There is a natural way to multiply two copies of $X^2$ by fusing the middle two $X$'s to the identity. With this multiplication, gauging $X^2$ gives back the original theory, with $X$ as the duality line~\cite{GeneralGauging}. In particular, $\T_3$ should be self-dual under gauging $1+M$, with duality line $L$.

What evidence do we have for $L^2=1+M$? Consider a boundary condition $B$ and its proposed images $LB$ and $MB$. Moving one of the two $L$ lines across the annulus gives $Z_{LB,LB}=Z_{B,B}+Z_{B,MB}$. For one such triple we find eight nonidentity Virasoro primaries with $h<5.8$ on the left. Their dimensions agree to within $10^{-4}$ with those of the two boundary-preserving and six boundary-changing primaries on the right.

\subhead{Theories $\T_4,\T_5$ with $c\simeq1.1713545$}%
Here we encounter for the first time two distinct theories at the same $c$. We propose that each is obtained from the other by gauging a $\Z_2$ symmetry. In particular, of the thirteen relevant scalars of $\T_5$, eight are even and five are odd. The latter are replaced upon gauging by seven scalars from the twisted sector, accounting for the fifteen relevant scalars of $\T_4$.

We can test this proposal by comparing the structure constants among the eight even scalars. All 120 should agree in the two theories, up to a choice of signs for the fields. We used common dimensions and initial data in the two fits and fixed the signs using 22 of the structure constants. The remaining 98 agree to $6.9\times10^{-5}$ in relative norm~\cite{Supplement}. We also propose that $\Z_2$ gauging relates $\T_7$ to $\T_8$ and $\T_{16}$ to $\T_{17}$.

\begin{figure}[tb]
\centering\input{figures/gauging-v2}
\caption{\label{fig:gauging}Proposed gaugings at $c\simeq1.2021$. Double arrows include gauging the dual symmetry. The scalar at $0.08178$ distinguishes $\T_{11}$ from $\T_{10}$.}
\end{figure}
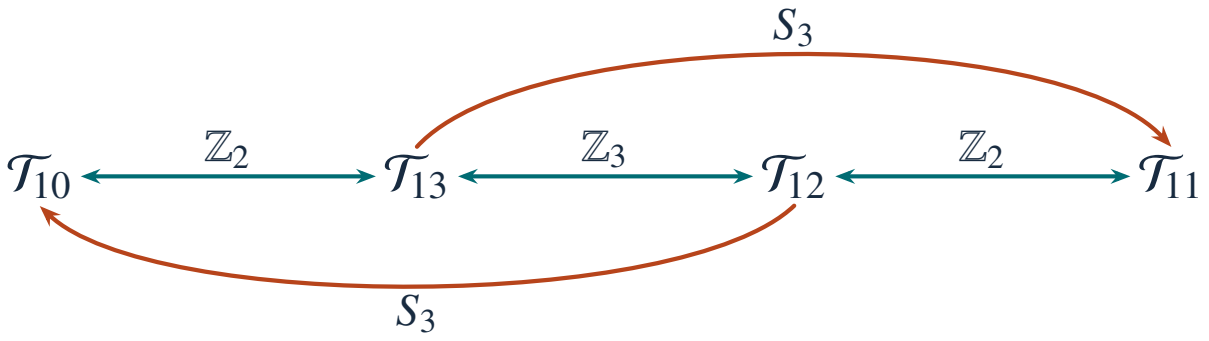

\subhead{Theories $\T_{10},\ldots,\T_{13}$ with $c\simeq1.202106$}%
Here we find four theories which appear to be related by the gaugings shown in Figure~\ref{fig:gauging}. We propose that $\T_{13}$ has $S_3$ symmetry. Gauging a $\Z_2$ subgroup gives $\T_{10}$, gauging $\Z_3$ gives $\T_{12}$, and gauging all of $S_3$ gives $\T_{11}$. Interestingly, $\T_{12}$ should itself have $S_3$ symmetry, with the roles of $\T_{10}$ and $\T_{11}$ interchanged. In particular, both $\T_{10}$ and $\T_{11}$ should have $\mathrm{Rep}(S_3)$ symmetry~\cite{Bhardwaj,GeneralGauging}.

Let us mention one test of this picture. Gauging $\Z_3$ in $\T_{13}$ should leave the spectrum twisted by a transposition unchanged, since the three transpositions are conjugate. On the other hand, the integer-spin part of this spectrum becomes the odd sector of $\T_{10}$ upon gauging the transposition. We could thus predict the integer-spin spectrum in the transposition-twisted sector of $\T_{12}$ from the local operators of $\T_{10}$. We subsequently recovered all 32 predicted levels up to $\Delta=3.75$ to within $10^{-4}$. Including half-integer spins and counting both signs of the spin, we find agreement for all 72 entries to within $2.3\times10^{-4}$~\cite{Supplement}.

\subhead{Theories $\T_{14},\T_{15}$ with $c\simeq1.2044755$}%
The relation between these two theories is rather mysterious. They agree within our numerical precision both in $c$ and in the scalar gap $\gap\simeq0.076357$. Moreover, both appear to be self-dual under $\Z_2$ gauging, as was the case for $\T_1$. Nevertheless, the dimensions of their second scalars are quite different, $0.119411$ and $0.097081$ respectively.

Could one of these theories be an orbifold of the other? In either theory the lightest scalar $\phi$ is nondegenerate. An ordinary internal symmetry can only change its sign. It follows that every nondegenerate scalar appearing in the OPE of $\phi$ with itself must be a singlet. In $\T_{14}$ this OPE contains a scalar of dimension $0.212252$ which is absent from $\T_{15}$. Conversely, in $\T_{15}$ it contains a scalar of dimension $0.097081$ which is absent from $\T_{14}$. Both scalars are nondegenerate and would therefore have to survive gauging. Thus, assuming our light spectra and structure constants are correct, we can rule out a direct gauging of an ordinary finite group in either direction.

There is nevertheless a striking regularity in the difference of the two spectra. Our data suggest that the difference of their torus partition functions is precisely one half the difference of the partition functions of two compact free bosons at different radii~\cite{Supplement}. We do not understand the origin of this relation.

\head{Lattice models}%
Having found $\T_1,\ldots,\T_5$ in the bootstrap, we looked for lattice realizations. At each site $i$ of the square lattice we put a spin $\sigma_i$ taking values in the vertices of a graph. We consider the nearest-neighbor Hamiltonian
\begin{equation}
 \beta H[\sigma]=-\sum_{\langle ij\rangle}\log W_{\sigma_i\sigma_j}\,,
 \label{eq:lattice-hamiltonian}
\end{equation}
with the same symmetric matrix of Boltzmann weights $W$ on horizontal and vertical bonds. We take $W_{ab}>0$ if $a=b$ or if $a$ and $b$ are adjacent on the graph, and $W_{ab}=0$ otherwise.

\begin{figure}[tb]
\centering\resizebox{.94\columnwidth}{!}{\input{figures/graphs-v2}}
\caption{\label{fig:graphs}Candidate lattice realizations. Each vertex stands for a value of the spin and each edge for an allowed pair of unequal neighboring spins. Gauging the reflection of the graph for $\T_5$ gives the model for $\T_4$.}
\end{figure}
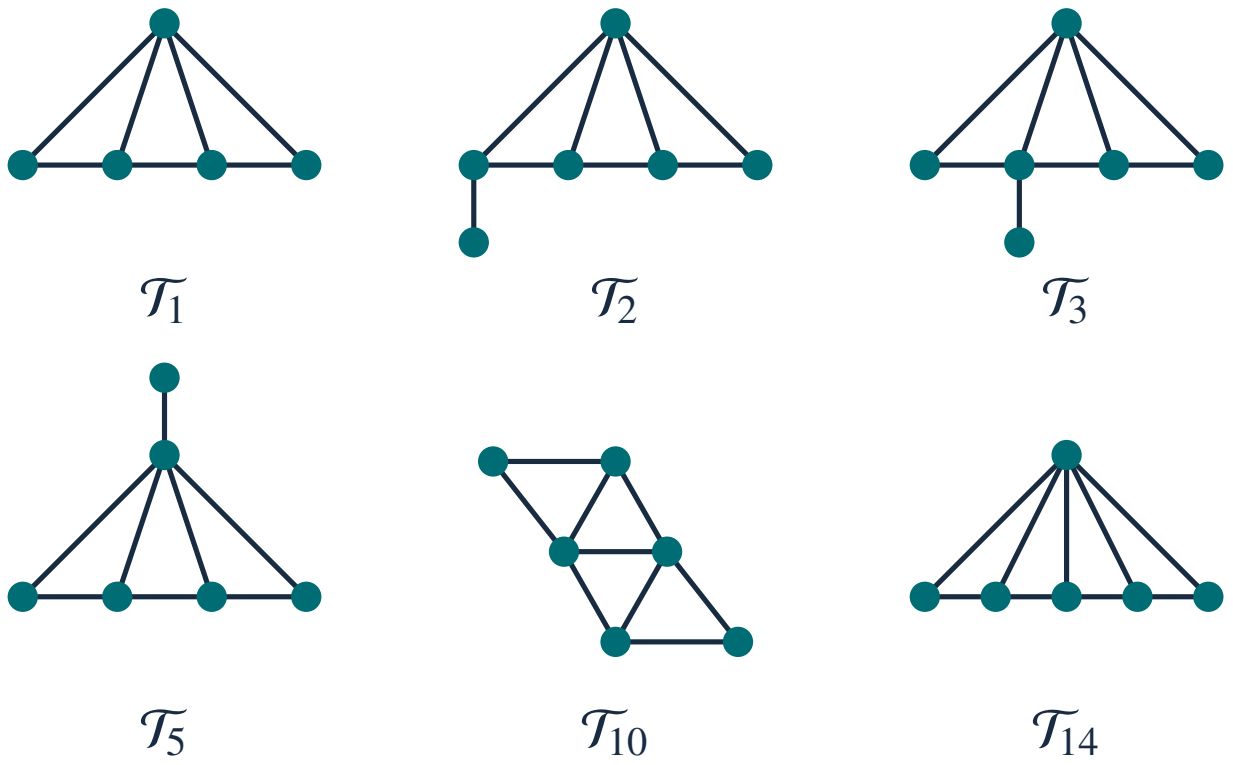

Consider for example $\T_1$. We would like a $\Z_2$ symmetry and six tunable parameters, one for each even relevant scalar. Imposing the reflection symmetry of the first graph in Figure~\ref{fig:graphs} leaves three diagonal and four off-diagonal weights, hence precisely six independent ratios.

There are three inequivalent ways of attaching a sixth vertex to just one of the original five. Remarkably, these give candidate models for $\T_2$, $\T_3$ and $\T_5$. The graph for $\T_5$ retains the reflection symmetry, so we can also study $\T_4$ by imposing twisted boundary conditions.

To locate the critical point we use tensor network renormalization (TNR)~\cite{EvenblyVidal,LoopTNR,DefectTNR} to follow the model to large distances. At successive scales we tune the couplings to make the finite-size estimate of $c$ stationary. We can then read off the dimensions and spins from the energies and momenta on the cylinder. In the case of $\T_2$, we used the bootstrap value of $c$ to choose between candidate critical points.

Table~\ref{tab:bulk} compares the resulting spectra with our bootstrap predictions. The agreement extends to all the relevant scalars, as well as the lightest primaries of spins one and two. In $\T_1$ we can go further and compare the relative signs of diagonal structure constants. All 42 signs we tested agree. For further lattice tests, including those of the last two models in Figure~\ref{fig:graphs}, see Ref.~\cite{Supplement}.

We can also use the five-state model to test the proposed RG flows in Figure~\ref{fig:flows}a. Restoring the missing edges of the graph allows us to start close to the integrable $\PF$ point~\cite{FZ,Rajabpour}. The advantage of the lattice is that we can follow both flows in the same model. We extract the dimension of the lightest order operator from the lowest $C$-odd state on the periodic cylinder, and that of the lightest disorder operator from the lowest $C$-even state on the $C$-twisted cylinder. Self-duality of $\T_1$ predicts that their dimensions should become equal in the IR. Indeed, we see the two dimensions approach the bootstrap prediction for the gap of $\T_1$ from opposite sides (Figure~\ref{fig:flows}b).

\begin{figure}[tb]
\centering\includegraphics[width=\columnwidth]{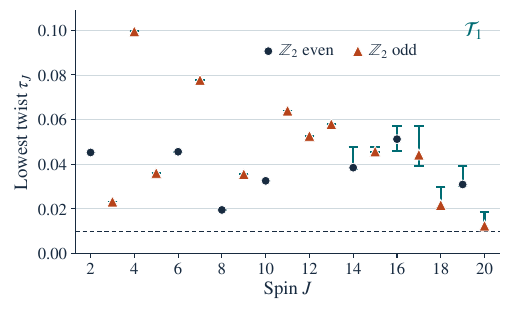}
\caption{\label{fig:twists}Lowest twist in $\T_1$ at spins $2\leq J\leq20$. Circles and triangles denote $\Z_2$-even and $\Z_2$-odd primaries, respectively, in the mixed-correlator fit. The bars show error estimates (Appendix~\ref{app:results}). The dashed line marks $\theta=(c-1)/12$.}
\end{figure}

\begin{figure}[t]
\centering\includegraphics[width=\columnwidth]{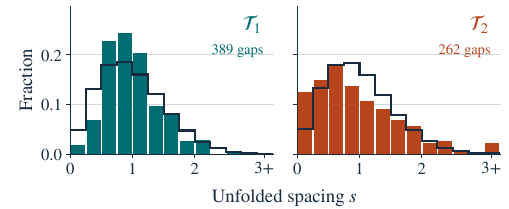}
\caption{\label{fig:spacing}Spacings between consecutive Virasoro primaries in the same symmetry sector, in units of the local mean spacing. The curves show the prediction of the Gaussian orthogonal ensemble for sectors of the same sizes. The last bin includes all spacings $s\geq3$.}
\end{figure}

\head{High-energy universality}%
Figures~\ref{fig:twists} and~\ref{fig:spacing} illustrate two ways of exploring the high-energy spectrum. We can follow the lightest operator of each spin to large spin, or we can fix the spin and go up in dimension.

\subhead{Low twist}%
Figure~\ref{fig:twists} shows the lowest twist $\tau_J=\Delta-|J|$ at each spin $J$ in $\T_1$. Assuming a positive twist gap, modular invariance implies that twists accumulate at $\theta=(c-1)/12$ at large spin~\cite{PalQiao,PalQiaoRees}. If the twist gap saturates this upper bound, we should find primaries arbitrarily close to the dashed line from above and none below it.

We see that $\tau_J$ fluctuates considerably with $J$, coming closest to the line at the largest spin shown. The bars in Figure~\ref{fig:twists} give bounds on $\tau_J$ obtained from modular invariance assuming the low-lying spectrum specified in Appendix~\ref{app:results}. The lower bound lies above the line at every spin shown. We cannot yet exclude a sequence of twists tending to zero at larger spin.

\begin{figure*}[t]
\centering\includegraphics[width=\textwidth]{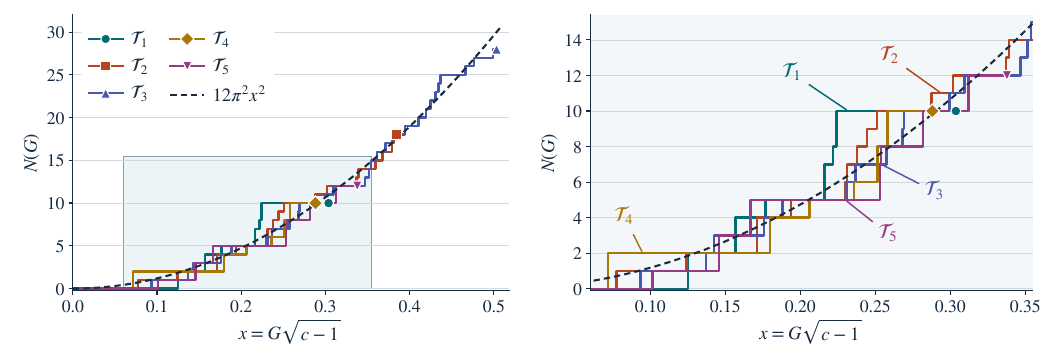}
\caption{\label{fig:count}Number $N(G)$ of elementary boundary conditions with $g<G$ in $\T_1,\ldots,\T_5$. The dashed curve is the conjectured law $N=12\pi^2 x^2$, where $x=G\sqrt{c-1}$. Symbols mark the limits of our completeness tests. The right panel enlarges the shaded region.}
\end{figure*}

\subhead{Level spacings}%
Let us now fix the spin. Do consecutive Virasoro primaries exhibit level repulsion, as one would expect in a chaotic theory? We should only compare operators with the same quantum numbers. In $\T_1$ we must therefore take into account the noninvertible symmetry~\cite{CatRMT}. For example, two $\eta$-even operators need not repel if the duality line $N$ acts on them with opposite signs.

Figure~\ref{fig:spacing} shows the distribution of spacings after we divide by the local mean spacing in each sector. The most striking difference between the two theories is in the first bin, which counts spacings smaller than a quarter of the mean. In $\T_1$ we find considerably fewer such pairs than predicted by the Gaussian orthogonal ensemble (GOE), whereas in $\T_2$ we find more. Restricting to the highest dimensions available, the deficit in $\T_1$ disappears. The excess in $\T_2$ persists, although we have rather few levels left.

We are optimistic that further improvements to the methods of this paper will allow us to resolve higher energy levels and compare them conclusively with random matrix theory.

\subhead{Eigenstate thermalization}%
What about the statistics of structure constants? On a strip the matrix elements of a light boundary primary $\phi_i$ between heavy primary states $a,b$ are simply the boundary structure constants $c_{iab}$. We can thus test the eigenstate thermalization hypothesis~\cite{FullETH} using 1d crossing alone.

Dividing $|c_{iab}|^2$ by the universal prediction for its local average~\cite{Czero,Numasawa} and averaging over heavy states, we find agreement with unity to within $2\%$ in both theories, with no adjustable normalization. The two theories differ more markedly in the normalized fourth moment. After accounting for the symmetries, we find it is close to the Gaussian value in $\T_2$, but substantially smaller in $\T_1$ (Appendix~\ref{app:results}).

\head{Counting elementary boundary conditions}%
We have argued that a single boundary condition suffices to reconstruct the bulk CFT. Conversely, it is interesting to fix the bulk theory and study the space of its elementary boundary conditions. The number of degrees of freedom on a boundary condition is measured by its $g$-function~\cite{Affleck}. Given a pure Virasoro theory and positive real number $G$, let $N(G)$ be the number of elementary boundary conditions with $g<G$. Our bootstrap data shows that $N(G)$ exhibits a universal behaviour for $G\gg 1$.

The annulus gives us a practical way of finding new boundary conditions~\cite{Cardy,FKSBoundaryEntropy,Collier,Meineri,NeuralAnnulus}. A candidate boundary must be consistent both with itself and with every boundary we have already found. In particular, in each case the annulus partition function must give a spectrum of boundary operators with nonnegative integer multiplicities. In this way we have found 384 candidate elementary boundary conditions in $\T_1,\ldots,\T_5$.

In order to study the growth of $N(G)$, it is important to know whether we have missed any boundaries. We therefore restrict to the range of $G$ in each theory where we have tested our list for completeness. Figure~\ref{fig:count} shows a striking regularity. When we plot $N(G)$ as a function of $G\sqrt{c-1}$, the five counting functions appear to follow the same parabola. A joint fit to $K(c-1)G^2$ gives $K\simeq118.38$, remarkably close to $12\pi^2\simeq118.44$.

We are thus led to conjecture that in any compact unitary pure Virasoro CFT with $c>1$,
\begin{equation}
 N(G)\sim 12\pi^2(c-1)G^2\qquad (G\to\infty).
 \label{eq:law}
\end{equation}
It would be very interesting to find a theoretical explanation for the quadratic growth and determine its coefficient.

\head{Discussion}%
We have demonstrated that mixed correlator Virasoro four-point bootstrap on a line can be used as a machine to discover new pure Virasoro CFTs. Combining it with bulk sewing constraints then leads to highly accurate predictions for bulk and boundary CFT data. The lattice comparisons confirm the predicted dimensions and symmetry selection rules. Finding seventeen candidates in such a narrow range of $c$ suggests that compact CFTs with only Virasoro symmetry are indeed be commonplace.

It should be stressed that the methods of the present paper do not produce rigorous exclusions of the kind achievable for example through semi-definite programming. It will be valuable to develop dual algorithms which can isolate Virasoro CFTs to comparable (or better) accuracy.

There are two natural directions in which to push our methods further. At fixed $c$, extending the spectra and structure constants to larger dimensions will allow us to study the onset of high-energy universality more accurately. At larger $c$, we would like to search for theories with a large scalar gap, to make contact with holography and black hole physics.

Finally, reference~\cite{Mazac} reformulates Virasoro CFTs and their boundary conditions in terms of quantum homogeneous spaces for the locally compact quantum group $\mathrm{SL}^+_b(2,\mathbb{R})$. Our results provide concrete examples of these noncommutative spaces. In fact, this picture was central in motivating the present work. We believe that it can teach us a lot more about the space of Virasoro CFTs.

\head{Code and data}%
The search code and numerical data are available at \href{https://github.com/Canonical111/boundary}{\mbox{\texttt{github.com/Canonical111/boundary}}}. We also include the \href{https://github.com/Canonical111/boundary/blob/main/docs/history/execute-quantum-boundary-spaces.md}{prompt history} leading to the discovery of $\T_2$, the first theory we found. We also include several further CFT candidates which we think are promising but are not present in the paper.

\head{Use of artificial intelligence}%
AI models carried out most of the numerical work in this article. They designed the searches, wrote and tested the solvers, ran the calculations and compared the results at different truncation orders. We also used AI to draft and revise the manuscript. The models included OpenAI's GPT-6.3 Astra and Anthropic's Claude Opus 5.5 and 5.6. The authors take responsibility for the content of this Letter.

\begin{acknowledgments}
\head{\acknowledgmentsname}%
D.M.\ thanks Anshul Adve, Leonardo Rastelli, and Sridip Pal for discussions and acknowledges support from the European Research Council
under the European Union's Horizon Europe programme (ERC Consolidator Grant HARMONICON, No.~101231994). Z.Z.\ is supported by Simons Foundation grant~\#994308 for the Simons Collaboration on Confinement and QCD Strings. Research at Perimeter Institute is supported in part by the Government of Canada through
Innovation, Science and Economic Development Canada and by the Province of Ontario through
the Ministry of Colleges, Universities, Research Excellence and Security.
This work used the Symmetry cluster at the Perimeter Institute.
\end{acknowledgments}

\bibliography{refs-v2}

\clearpage
\input{end-matter-v2}
\clearpage
\input{appendix}
\end{document}


\begin{center}
{\large Supplemental Material for}\\[3pt]
{\Large\bfseries 1d bootstrap is all you need}\\[6pt]
{\large Dalimil Mazáč and Zechuan Zheng}
\end{center}

\head{Counting spectra}%
We count each local spectrum once. We propose that gauging $\T_5$ gives a second theory, $\T_4$, while gauging $\T_1$ gives back $\T_1$.

Our best estimate for $\T_1$ is $c=1.11752526217$. The spectral relations on p.~S2 suggest a common central charge for $\T_{10},\ldots,\T_{13}$ even though we find $1.20210670$ for $\T_{10},\T_{13}$ and $1.20210624$ for $\T_{11},\T_{12}$. At fixed $c$ we order the candidates by fitted scalar gap. For $\T_{14},\T_{15}$ the difference of $1.4\times10^{-8}$ only fixes the labels. We cannot resolve a physical splitting.

\begin{table}[ht]
\caption{\label{tab:all}Checks of the bulk reconstruction. $M$ and $n$ count nonidentity Virasoro primaries with fitted dimensions below $2.72$ and $2$, respectively, including multiplicity and both signs of spin. Of the $n$ primaries, $n_0$ are scalars. Unless otherwise specified, comparisons in the last column extend to $\Delta=2$. Sector counts can include twisted fields and thus exceed $n$.}
\centering
\fontsize{9.5}{11.8}\selectfont
\setlength{\tabcolsep}{6pt}
\begin{tabular*}{\linewidth}{@{\extracolsep{\fill}}lrrrl@{}}
\toprule
CFT & $M$ & $n$ & $n_0$ & Selected check\\
\midrule
$\T_1$ & 27 & 17 & 11 & Modular $S$ discrepancy of $8\times10^{-12}$ at eight points.\\
$\T_2$ & 29 & 17 & 13 & The reference disk and sphere fits agree on all 455 OPE signs.\\
$\T_3$ & 29 & 17 & 13 & All 129 forbidden couplings are below $7\times10^{-5}$.\\
$\T_4$ & 31 & 19 & 15 & Relative error $6.9\times10^{-5}$ for 98 even couplings.\\
$\T_5$ & 29 & 17 & 13 & Forbidden couplings have relative norm $1.5\times10^{-7}$.\\
$\T_6$ & 32 & 19 & 15 & Two boundaries agree on 129 levels through $5.75$.\\
$\T_7$ & 33 & 20 & 16 & A fresh boundary search recovers all 20 levels.\\
$\T_8$ & 31 & 18 & 14 & Two boundaries agree on all 18 levels.\\
$\T_9$ & 31 & 18 & 14 & Three boundaries give gaps from $0.07384$ to $0.07396$.\\
$\T_{10}$ & 34 & 20 & 14 & Two boundaries agree on all 20 levels.\\
$\T_{11}$ & 32 & 20 & 16 & All 20 levels recur at a second truncation.\\
$\T_{12}$ & 35 & 21 & 15 & All 72 twisted entries match through $3.75$ (52 measurements).\\
$\T_{13}$ & 39 & 21 & 11 & Two boundaries recover 44 and 43 of 44 sector entries.\\
$\T_{14}$ & 37 & 20 & 14 & Two boundaries agree on 66 levels through $3.75$.\\
$\T_{15}$ & 34 & 18 & 14 & Two starts reproduce 66 levels through $3.75$ in the $E+T$ spectrum (p.~S2).\\
$\T_{16}$ & 31 & 20 & 16 & All 42 sector entries recur at three orders.\\
$\T_{17}$ & 33 & 19 & 15 & 66 levels recur through $3.75$ at orders 22 and 26.\\
\bottomrule
\end{tabular*}
\end{table}

\head{A common modular test}%
Could we have missed any light fields? Assume a compact unitary local bosonic CFT with a unique vacuum, integer spins and a modular invariant torus partition function. Allow $c$ to vary by $10^{-5}$ about the fitted value. For each of the $M$ entries in Table~\ref{tab:all}, require a primary of the indicated spin within $0.00025$ of its fitted dimension below two and $0.00050$ otherwise. Overlapping intervals still require distinct primaries. Assume any additional nonidentity primary has $\Delta\geq0.055$.

A linear combination of modular crossing equations bounds the number of additional primaries through $\Delta=2$.
The functional is nonnegative on the remaining spectrum. We bound it over the dimension intervals, allowing the same shift of $c$ for all states and accounting for chiral null states. The largest of the seventeen upper bounds is $0.99814$ after rounding up. The count is integral, so the assumed list is complete through two. This conditional test cannot establish that the required states exist.

In $\T_6$ and $\T_9$ the scalars near $1.9999993$ and $2.000117$ can cross the cutoff, so either count can be 18 or 19.

\head{Independent checks and shared inputs}%
Changing the truncation tests stability. Changing the boundary tests the reconstruction itself. The two starts for $\T_{15}$ give the same boundary. In $\T_6$ two additional scalar signals above three remain unresolved on the second boundary, as do two more in $\T_{16},\T_{17}$ at order 32.

We also extract spectra and OPE coefficients of boundary-changing fields. In $\T_8$ the two determinations of the first boundary-changing weight give $0.74807652$ and $0.74807649$. In $\T_1$ the first primary on $A_1^0$ reappears as an operator changing $A_1^+$ to $A_1^-$.

Only some later searches assigned internal parities to boundary fields. Predictions from $\T_{10}$ prompted us to study the new boundary solution leading to $\T_{12}$.

We see no Virasoro primary conserved currents in the resolved spectra of $\T_1$ through $\T_5$. Searches imposing $\Delta>|J|+0.007$ exclude currents by construction. The conjecture of pure Virasoro symmetry goes beyond these computations.

\newpage
\begin{center}
{\large\bfseries Relations between theories at the same central charge}
\end{center}

\head{A test using only local spectra}%
Can we recognize a $\Z_2$ orbifold from two local spectra without assigning charges in advance?
Gauging keeps the even sector and replaces the odd sector. The two partition functions thus take the form $E+O$ and $E+T$. Here $E$ and $O$ count even and odd ordinary states, $T$ counts invariant twisted states and $H$ counts the remaining twisted states, of half-odd-integer spin.
For a nonanomalous $\Z_2$ symmetry, interchanging the cycles of the torus gives
\begin{equation}
 \begin{pmatrix}E\\ O\\ T\\ H\end{pmatrix}\!(-1/\tau)
 =\frac12
 \begin{pmatrix}
 1&1&1&1\\
 1&1&-1&-1\\
 1&-1&1&-1\\
 1&-1&-1&1
 \end{pmatrix}
 \begin{pmatrix}E\\ O\\ T\\ H\end{pmatrix}\!(\tau).
 \label{eq:mod}
\end{equation}
We assume a compact unitary bosonic theory with one invariant vacuum, equal left and right central charges and ordinary Virasoro characters.
We allow a common $c$ within $10^{-5}$ of the first fit. Each primary with fitted $\Delta<2$ is required within $0.00025$ of its fitted dimension, even if the interval crosses two. We assume no additional primaries below two. These windows are hypotheses on the input data.

We group overlapping dimension intervals at fixed $|J|$ and allow the full range of each group. If it contains $a$ and $b$ primaries in the two spectra, any $m=0,\ldots,\min(a,b)$ could belong to $E$. The other multiplicities are $a-m$ in $O$ and $b-m$ in $T$. We leave $H$ free. A linear functional that is nonnegative on all allowed additional states and strictly positive on the sum of the required contributions contradicts Eq.~\eqref{eq:mod}. We bound the functional over continuous intervals and minimize over all remaining multiplicity choices before discarding a branch. We use the same assignment on both sides of a proposed self-orbifold.

Of the 27 unordered pairs at common $c$, including 17 diagonal pairs, 19 are excluded under these assumptions. The eight left are precisely the five distinct pairs and three self-orbifolds in the last column of Table~I of the Letter. For example, of 768 assignments for $\T_4,\T_5$, one survives. For $\T_{14},\T_{15}$ none survives, although each theory separately passes the test for a self-orbifold. Survival does not establish a symmetry or a gauging.

\head{Theories $\T_{10}$ through $\T_{13}$ with $c\simeq1.2021$}%
Suppose $\T_{13}$ has $S_3$ symmetry and gauging its normal $\Z_3$ gives $\T_{12}$, as proposed in Fig.~4 of the Letter. A reflection in the quotient lifts to the three conjugate transpositions in $S_3$. Averaging over the lifts therefore preserves the transposition-twisted trace. Since gauging a transposition in $\T_{13}$ gives $\T_{10}$, the integer-spin part of this trace in $\T_{12}$ should reproduce the odd sector of $\T_{10}$, and the half-integer parts should agree as well.

With four boundary probes at order 20 and disk angular order 26, we match 32 integer-spin entries within $0.000097$ and 40 half-integer entries within $0.000222$ through $\Delta=3.75$. The integer-spin prediction preceded the twisted disk calculation. We had seen three approximate half-integer levels. In $\T_{12}$ we fit both signs of integer spin and use reflection for negative half-integer spins, giving 72 comparisons from 52 measurements. The $\T_{10}$ prediction uses reflection for both. The proposed $\mathrm{Rep}(S_3)$ lines in $\T_{10}$ and $\T_{11}$ would follow from the full-group gaugings. Their junctions remain to be tested.

\head{Theories $\T_{14}$ and $\T_{15}$ with $c\simeq1.20447554$}%
In each of $\T_{14}$ and $\T_{15}$ the lightest scalar $\phi$ is Hermitian and nondegenerate. Any ordinary internal symmetry acts on it by a sign. A nondegenerate scalar $\chi$ with $C_{\phi\phi\chi}\ne0$ must therefore survive every ordinary finite-group orbifold. In $\T_{14}$ we find $\Delta_\chi\simeq0.212252$ with $|C_{\phi\phi\chi}|\simeq0.846607$. In $\T_{15}$ we find $\Delta_\chi\simeq0.097081$ with $|C_{\phi\phi\chi}|\simeq0.823204$. Each scalar is absent from the other spectrum. Assuming these nonzero couplings and the light spectra, this rules out a direct ordinary gauging in either direction. A sequence of gaugings through other theories or a generalized gauging remains possible.

There is nevertheless a striking relation. For $\tau=u+\mathrm i y$, define the circle partition function
\begin{equation}
 Z^{\mathrm{circ}}_x(\tau)=\frac{1}{|\eta(\tau)|^2}
 \sum_{n,m\in\Z}e^{-2\pi y(xn^2+m^2/(4x))+2\pi\mathrm i u n m}.
\end{equation}
Writing $B=(c-1)/12$ and fixing $b=0.21225229-B\simeq0.19521266$ from $\T_{14}$, we conjecture
\begin{equation}
 Z_{14}-Z_{15}=\tfrac12\big(Z^{\mathrm{circ}}_b-Z^{\mathrm{circ}}_a\big),
 \qquad a=1/(64b)\simeq0.08004091 .
 \label{eq:circle}
\end{equation}
Terms with $4\mid n$ cancel under $(4j,m)\leftrightarrow(4m,j)$. The others give unit changes of multiplicity at spin $nm$ and dimension $B+xn^2+m^2/(4x)$ for $n>0$. In particular $B+a\simeq0.097081$ reproduces the second scalar in $\T_{15}$. We inferred the scales from the light spectra. We match at fixed spin and proposed $\Z_2$ parity ($+$ for odd $n$, $-$ for even $n$), with tolerances $0.0025$ for scalars and $0.0006$ otherwise.

For $\T_{15}$ we use $E+T$, which is better resolved than $E+O$. The $O$ and $T$ sectors agree on all ten entries below two, but only 29 entries match in lists of 31 and 35 through $3.75$. Adding the uncancelled tower of $a$ to $\T_{14}$ and that of $b$ to $\T_{15}$ gives 75 matches out of 75 through $3.75$, including common fields. Using $E+O$ instead gives 69 matches in lists of 75 and 71. Through $5.75$ the $E+T$ comparison gives 164 matches in lists of 176 and 173. Constructing an interface that would explain this relation remains open.

\newpage
\begin{center}
{\large\bfseries Lattice realizations and tests of the operator products}
\end{center}

\head{From spectra to lattice models}%
For $\T_1$ through $\T_5$ we looked for lattice realizations after predicting the light spectra by bootstrap. The 65 scalar comparisons in Table~II of the Letter use 57 distinct lattice measurements, since $\T_4$ and $\T_5$ share eight even scalars.
The same tensor that gives the ordinary spectrum of $\T_5$ also gives the twisted levels entering $\T_4$.
For $\T_{14}$, earlier lattice work had suggested the central charge independently recovered in the boundary search.

\begin{table}[ht]
\caption{\label{tab:lattice}Tests of five candidate graph models with late measurements at all three bond dimensions $\chi$. Here $q$ is the number of spin values and $L$ the cylinder circumference used to select the initial weights.
The two gap columns compare the bootstrap prediction recorded before the TNR test with the value at $\chi=36$.
$\epsilon_5$ is the mean absolute deviation of the first five scalar levels, used in selecting graphs. $\epsilon_{11}$ measures the deviations of the next three scalar levels and the first eight levels of spin $+1$, including descendants.}
\centering
\fontsize{9.5}{12.5}\selectfont
\setlength{\tabcolsep}{3pt}
\begin{tabular*}{\linewidth}{@{\extracolsep{\fill}}lcccccccc@{}}
\toprule
& & & \multicolumn{2}{c}{Scalar gap} & $\epsilon_5$ & \multicolumn{3}{c}{$\epsilon_{11}$}\\
\cmidrule(lr){4-5}\cmidrule(lr){6-6}\cmidrule(lr){7-9}
CFT & $q$ & $L$ & Prediction & TNR & $\chi=36$ & $\chi=28$ & $\chi=32$ & $\chi=36$\\
\midrule
$\T_6$ & 7 & 7 & 0.058419 & 0.056946 & 0.002961 & 0.008786 & 0.008559 & 0.009138 \\
$\T_9$ & 7 & 7 & 0.073883 & 0.072995 & 0.001068 & 0.004948 & 0.004567 & 0.004692 \\
$\T_{10}$ & 6 & 8 & 0.073355 & 0.073209 & 0.000416 & 0.002400 & 0.001119 & 0.000394 \\
$\T_{14}$ & 6 & 8 & 0.076357 & 0.076280 & 0.000366 & 0.002613 & 0.001016 & 0.000580 \\
$\T_{16}$ & 7 & 7 & 0.072581 & 0.073590 & 0.001794 & 0.019409 & 0.018476 & 0.017329 \\
\bottomrule
\end{tabular*}
\end{table}

For each graph in Table~\ref{tab:lattice} we use the same initial weights at all three bond dimensions and take the median of the last three estimates of each level. We compare levels in order of increasing dimension at fixed spin, retaining multiplicities. We fit no velocity and skip no levels. The predictions predate these TNR tests and for $\T_{16}$ differ slightly from Table~I. We used the light spectrum to select graphs and had access to earlier comparisons.

How well do the models reproduce the next eleven levels? For $\T_{16}$ at $\chi=36$ the error on the gap is about $0.001$, yet the mean error on these levels is $0.0173$. For $\T_{10}$ and $\T_{14}$ the latter decreases at both steps in $\chi$, reaching $0.00039$ and $0.00058$, respectively. Convergence at fixed microscopic couplings remains open.

\head{Selection rules in the OPE}%
For $\T_1$ through $\T_5$ we determined the $286+455+455+680+455=2331$ unordered triples of relevant scalars. We tested the selection rules before imposing 297 zeros in the final tensors. Of these, 140 follow from the proposed $\Z_2$ in $\T_1$, another 28 from duality and 129 from $\mathrm{SO}(3)_7$ in $\T_3$. The only relevant singlet in the proposed $\mathrm{SO}(3)_7$ assignment has dimension $1.16562$.

In $\T_1$, couplings with repeated indices suggest that $N/\sqrt2$ has alternating eigenvalues on the six even scalars in order of dimension, starting with $+1$. Of their 56 couplings, the 28 then forbidden are at most $7.9\times10^{-9}$ in magnitude and the others at least $0.0126$.

In $\T_5$ the sphere fits suggest that scalars $2,4,7,10,13$ in Table~II are odd. In a fit initialized using the proposed gauging but with all couplings free, the norm of the 215 forbidden entries divided by that of the full tensor is $1.5\times10^{-7}$. The next best nontrivial sign assignment gives $0.28$. Gauging should split the boundary of smallest known $g$ in $\T_5$ into two with $g$ reduced by $\sqrt2$, as in Table~II.

The eight even scalars give another test. In $\T_4$ and $\T_5$ we use shared dimensions and initial data and fix field signs using 22 of their 120 couplings. The remaining 98 agree to $6.9\times10^{-5}$ in relative norm. Without sphere or torus insertion constraints the discrepancy rises to $3.6\%$.

\head{Perturbative checks of the flows}%
For the proposed parafermion flow to $\T_1$, cubic perturbation theory gives $0.0881$ and $0.2236$ for the two lightest twist fields, versus $0.0895$ and $0.2262$ from the bootstrap. For the fifth we find $1.88$ versus $1.69$. The first two odd dimensions come out to $0.0789$ and $0.2057$.

More tentatively, we propose that perturbing $\T_2$ by the scalar at $1.81967$ and tuning the other relevant couplings leads to the charge conjugation orbifold of the five-state parafermion.
At cubic order the four lightest dimensions agree within $0.003$, but the fifth is $0.384$ instead of $1/2$. With thirteen couplings we recover only $40\%$ of the required drop in $c$, a fraction sensitive to adding an irrelevant field.

\head{Rational comparison points in Fig.~1}%
At $8/7$ the five-state parafermion and its charge conjugation orbifold have gaps $4/35$ and $1/14$. At $81/70$ we show the bosonic $\mathrm{SM}(5)$ model with gap $3/35$. At $6/5$ we show $\mathrm{SU}(3)_2/\mathrm{U}(1)^2$, $W_3(5,6)$, its charge conjugation orbifold, and Ising times tricritical Ising, with gaps $1/5$, $4/45$, $3/40$ and $3/40$. We checked the gaps against the torus spectra in the QFT Zoo (cited in the Letter).

%% file: figures/flows-v2.tex
\begin{tikzpicture}[plot,rg/.style={ink,line width=1.1pt,-{Stealth[length=6pt,width=5pt]}},
gauging/.style={plotsea,line width=.95pt,dash pattern=on 3pt off 2pt},
directed/.style={-{Stealth[length=5pt,width=4.5pt]}}]
\node at (0,110) {(a)};
\node at (246,110) {(b)};
\coordinate (L) at (33,89);
\coordinate (R) at (174,89);
\coordinate (I) at (103.5,23);
\draw[gauging,{Stealth[length=5pt]}-{Stealth[length=5pt]},shorten >=5pt,shorten <=5pt] (L)--(R);
\node[text=plotsea,above=2pt] at (103.5,89) {$\mathbb{Z}_2$ gauging};
\draw[rg,shorten >=6pt,shorten <=5pt] (L)--(I) node[midway,below left=2pt] {RG};
\draw[rg,shorten >=6pt,shorten <=5pt] (R)--(I) node[midway,below right=2pt] {RG};
\draw[gauging,directed,shorten <=5pt,shorten >=5pt] (I) .. controls +(49,19) and +(49,-25) .. (I);
\node[anchor=west,text=plotsea] at (144,20) {$\mathbb{Z}_2$ gauging};
\fill[ink] (L) circle (3.3pt) (R) circle (3.3pt);
\fill[plotsea] (I) circle (3.5pt);
\node[above=5pt] at (L) {\large$\PF$};
\node[above=5pt] at (R) {\large$\PF/C$};
\node at (103.5,76) {$c=8/7$};
\node[below=4pt,align=center] at (I) {\large$\T_1$\\[1pt]$c\simeq 1.1175253$};
\begin{scope}[shift={(282,6)}]
\foreach \y/\tick in {0/0.07,20/0.08,40/0.09,60/0.10,80/0.11,100/0.12}{
 \draw[rulegray,line width=.35pt](0,\y)--(197,\y);
 \node[anchor=east] at (-2,\y) {$\tick$};}
\foreach \x/\tick in {0/3,34.2/7,68.4/11,102.6/15,136.8/19,171/23,196.65/26}{
 \draw[ink](\x,0)--++(0,-2.5);
 \node[anchor=north] at (\x,-3) {$\tick$};}
\draw[ink,line width=.5pt] (0,102)--(0,0)--(198,0);
\node[rotate=90] at (-30,50) {Effective $\Delta$};
\node at (99,-18) {$\log_2 L$};
\draw[ink,dash pattern=on 3pt off 2.4pt,line width=.65pt](0,38.9413)--(197,38.9413);
\draw[plotsea,line width=1.05pt] plot[mark=*,mark size=1.35pt,mark options={line width=.28pt,draw=white}] coordinates {(0.0000,95.1344) (8.5500,88.0110) (17.1000,77.3681) (25.6500,73.0507) (34.2000,69.9023) (42.7500,67.4057) (51.3000,63.2229) (59.8500,58.6991) (68.4000,54.4464) (76.9500,50.7231) (85.5000,47.7752) (94.0500,45.5204) (102.6000,43.7626) (111.1500,42.4534) (119.7000,41.5785) (128.2500,40.8999) (136.8000,40.4023) (145.3500,40.1325) (153.9000,39.9349) (162.4500,39.7076) (171.0000,39.4309) (179.5500,39.2884) (188.1000,39.3040) (196.6500,39.2916)};
\draw[rust,line width=1.05pt] plot[mark=square*,mark size=1.35pt,mark options={line width=.28pt,draw=white}] coordinates {(0.0000,14.6594) (8.5500,11.4148) (17.1000,13.3703) (25.6500,15.3406) (34.2000,17.6910) (42.7500,20.3394) (51.3000,23.1161) (59.8500,25.5302) (68.4000,27.8348) (76.9500,29.8732) (85.5000,31.6997) (94.0500,33.2795) (102.6000,34.5823) (111.1500,35.6420) (119.7000,36.4802) (128.2500,37.0608) (136.8000,37.5046) (145.3500,37.8369) (153.9000,38.1192) (162.4500,38.3429) (171.0000,38.4948) (179.5500,38.6002) (188.1000,38.6838) (196.6500,38.7178)};
\node[anchor=west,text=plotsea] at (45,83) {Periodic, odd};
\node[anchor=west,text=rust] at (42,9) {Twisted, even};
\node[anchor=east] at (197,67) {$\Delta_{\rm gap}(\T_1)$};
\draw[ink,thin,directed] (175,61)--(159,42);
\end{scope}
\path ([xshift=-1pt,yshift=-1pt]current bounding box.south west) rectangle ([xshift=1pt,yshift=1pt]current bounding box.north east);
\end{tikzpicture}%

%% file: figures/gauging-v2.tex
\begin{tikzpicture}[plot]
  \foreach \k/\x in {10/0,13/71,12/142,11/213}
    \node[font=\normalsize] (t\k) at (\x,0) {$\T_{\k}$};
  \tikzset{cyclic/.style={{Stealth[length=3.7pt]}-{Stealth[length=3.7pt]},plotsea,line width=.78pt},
           full/.style={-{Stealth[length=4pt]},rust,line width=.8pt}}
  \draw[cyclic] (t10) -- node[above] {$\Z_2$} (t13);
  \draw[cyclic] (t13) -- node[above] {$\Z_3$} (t12);
  \draw[cyclic] (t12) -- node[above] {$\Z_2$} (t11);
  \draw[full] (t13.north) .. controls +(21,23) and +(-21,23) ..
    node[above] {$S_3$} (t11.north);
  \draw[full] (t12.south) .. controls +(-21,-20) and +(21,-20) ..
    node[below] {$S_3$} (t10.south);
\end{tikzpicture}

%% file: figures/graphs-v2.tex
\begin{tikzpicture}[plot]
\foreach \x/\y/\k in {0/0/1,70/0/2,140/0/3,0/-67/5}{
 \begin{scope}[shift={(\x,\y)}]
 \coordinate (z) at (0,22);
 \coordinate (a) at (-22,0);
 \coordinate (b) at (-7.333,0);
 \coordinate (c) at (7.333,0);
 \coordinate (d) at (22,0);
 \draw[ink,line width=.8pt] (a)--(d);
 \foreach \p in {a,b,c,d}{\draw[ink,line width=.8pt] (z)--(\p);}
 \ifnum\k>1
   \ifcase\k\or\or\coordinate (e) at (-22,-12);\coordinate (f) at (a);
   \or\coordinate (e) at (-7.333,-12);\coordinate (f) at (b);
   \else\coordinate (e) at (0,34);\coordinate (f) at (z);\fi
   \draw[ink,line width=.8pt] (f)--(e);
   \fill[plotsea] (e) circle(2.35pt);
 \fi
 \foreach \p in {z,a,b,c,d}{\fill[plotsea] (\p) circle(2.35pt);}
 \node at (0,-21) {$\T_{\k}$};
 \end{scope}}
\begin{scope}[shift={(70,-67)}] 
 \foreach \k/\x/\y in {0/-8/7,1/8/7,2/0/21,3/0/-7,4/-19/21,5/19/-7}{\coordinate (p\k) at (\x,\y);}
 \foreach \a/\b in {0/1,0/2,0/3,0/4,1/2,1/3,1/5,2/4,3/5}{\draw[ink,line width=.8pt] (p\a)--(p\b);}
 \foreach \k in {0,...,5}{\fill[plotsea] (p\k) circle(2.35pt);}
 \node at (0,-21) {$\T_{10}$};
\end{scope}
\begin{scope}[shift={(140,-67)}] 
 \foreach \k/\x/\y in {0/0/22,1/0/0,2/-11/0,3/11/0,4/-22/0,5/22/0}{\coordinate (p\k) at (\x,\y);}
 \foreach \a/\b in {0/1,0/2,0/3,0/4,0/5,1/2,1/3,2/4,3/5}{\draw[ink,line width=.8pt] (p\a)--(p\b);}
 \foreach \k in {0,...,5}{\fill[plotsea] (p\k) circle(2.35pt);}
 \node at (0,-21) {$\T_{14}$};
\end{scope}
\path ([xshift=-1pt,yshift=-1pt]current bounding box.south west) rectangle ([xshift=1pt,yshift=1pt]current bounding box.north east);
\end{tikzpicture}%

%% file: end-matter-v2.tex
\onecolumngrid
\appendix
\setcounter{secnumdepth}{1}
\newcommand{\appsubsection}[1]{\subsection*{\mdseries\itshape #1}}
\section{Further results and consistency checks}
\label{app:results}
\input{scalars-v2}

\begin{table}[!htb]
\caption{\label{tab:ends}The first five triples of elementary boundary conditions we found in $\T_1$, ordered by $g(A_i^+)$. We give the vacuum overlap $g$ and the weight $h$ of the lightest nonidentity boundary primary. The proposed action of the Ising lines is $\eta A_i^\pm=A_i^\mp$, $\eta A_i^0=A_i^0$, $NA_i^\pm=A_i^0$ and $NA_i^0=A_i^+\oplus A_i^-$~\cite{Rayhaun,Tube}.}
\centering\fontsize{8.5}{10}\selectfont
\renewcommand{\arraystretch}{1.16}
\begin{tabular*}{\columnwidth}{@{\extracolsep{\fill}}lrrlrr@{}}
\toprule
Boundary & $g$ & $h$ & Boundary & $g$ & $h$\\
\midrule
$A_1^\pm$ & 0.36444 & 2.64602 & $A_1^0$ & 0.51540 & 1.73521 \\
$A_2^\pm$ & 0.45770 & 1.95844 & $A_2^0$ & 0.64728 & 0.50262 \\
$A_3^\pm$ & 0.63070 & 0.43902 & $A_3^0$ & 0.89194 & 0.43902 \\
$A_4^\pm$ & 0.65372 & 0.48739 & $A_4^0$ & 0.92450 & 0.10786 \\
$A_5^\pm$ & 0.9284 & 0.10526 & $A_5^0$ & 1.3130 & 0.06769 \\
\bottomrule
\end{tabular*}
\end{table}

\appsubsection{Lattice comparison}
To compare the spectrum on the lattice with that of the CFT we put the model on a cylinder of circumference $L$. For an isotropic lattice, the eigenvalues of the transfer matrix for one step along the cylinder give
\begin{equation}
 \Delta_n \simeq \frac{L}{2\pi}\log\frac{\lambda_0}{|\lambda_n|}\,,
 \label{eq:lattice-gap}
\end{equation}
where $\lambda_0$ is the largest eigenvalue~\cite{Cardy:1986ie}. We must include descendants when identifying the primaries. For example, the stress tensor contributes a spin-two state below the lightest spin-two primary in each of the five theories.

For $\T_1$ we extrapolate the gaps at bond dimensions 40 and 48. We find $c=1.1175\pm0.0008$, where the uncertainty is systematic. For $\T_2$ we take the median over late renormalization steps at each of the two bond dimensions 24 and 28 and average the two estimates. Over the five theories the root mean square discrepancy in the relevant scalar dimensions ranges from $0.00083$ to $0.0041$ (Table~\ref{tab:bulk}).

The lattice also allows us to test the proposed symmetries. In $\T_3$, for example, do we see the selection rules of $\mathrm{SO}(3)_7$? We use the response of the lattice spectrum to perturbations to estimate three-point couplings. Among 300 triples set aside for this test, we compare each allowed coupling with each forbidden one. In $85\%$ of the pairs the allowed coupling has the larger response in absolute value.

For $\T_4$ and $\T_5$ we can test the proposed gauging directly. Inserting a reflection twist around the cylinder in the model for $\T_5$ gives access to the seven relevant scalars of $\T_4$ absent from $\T_5$. In particular the lightest invariant twist field has dimension $0.054926$, in excellent agreement with the bootstrap gap $0.0549125$ of $\T_4$.

\appsubsection{The lightest operator at fixed spin}
We assume a compact, unitary, parity-invariant CFT with a unique vacuum and integer spins. Each input interval requires a distinct primary of specified spin and, for $J\ne0$, its parity partner. For $\T_1$ we also assume a nonanomalous $\Z_2$ symmetry and self-duality under gauging it.

For $J\geq2$ the spin-$J$ Fourier coefficient of the reduced partition function sums exponentials of twists, with a null subtraction for spin-$(J+1)$ currents. We exclude an interval by bounding its primary count below one. A holomorphic current preserves $\bar h$ and shifts $h$ by integers. Crossing of two currents in a primary state can force a shifted weight into a gap.

For Figure~\ref{fig:twists} we assume 291 levels of specified spin, charge and rank, with no others below $\Delta\simeq10.044$. We take the smaller lower endpoint and the smaller upper endpoint across the two charges. At spin 18 the intervals overlap, while at spin 20 the lightest primary must be $\Z_2$-odd. The fit includes the twisted partition function. Several points lie just outside their intervals. The largest discrepancy is $3.4\times10^{-7}$ at spin 13.

In $\T_2$ the smallest fitted twist through spin 11 is $0.02482$ at $J=10$, compared with $\theta\simeq0.01234$. Assuming 178 intervals and no other primaries below $\Delta=9$, we exclude primary currents through spin 31 and obtain positive lower bounds on $\tau_J$ through spin 21. The weakest is $0.000666$.

At higher spins two fits to modular moments agree on the count below twist $0.5$ at 106 of 107 common spins across both theories. Yet we can fit spins 12--79 in $\T_1$ with all twists at least $1.4\theta$ or with a twist of $10^{-6}\theta$ at spin 78, with comparable residuals. Neither extrapolation enters Figure~\ref{fig:spacing}.

\appsubsection{Level statistics}
Counting only one sign of the spin, we find 442 nonidentity primaries below $\Delta=15.10$ in $\T_1$ and 273 below $\Delta=10.76$ in $\T_2$. We assume the scalars are even under reflection. The GOE comparison assumes an antiunitary symmetry squaring to one within each sector.

To compare spacings at different energies, we first unfold the spectrum. In a sector with $m\geq4$ levels, let $x_n$ be the integral of the smoothed vacuum density up to $\Delta_n$. We normalize the spacings to have unit mean in that sector,
\[
 s_n=(m-1)\frac{x_{n+1}-x_n}{x_m-x_1}\,.
\]
How common are spacings smaller than a quarter of the mean? We give the observed count and the GOE expectation for the full spectra of Figure~\ref{fig:spacing} and for the highest part of each spectrum. In the latter case we impose the lower cutoff before selecting sectors and unfolding.
\begin{center}
\begin{tabular}{@{}lcrrr@{}}
\toprule
CFT & Range of $\Delta$ & Spacings & $s<1/4$ & GOE\\
\midrule
$\T_1$ & $(0,15.10)$ & 389 & 7 & 19\\
        & $(11.70,15.10)$ & 131 & 7 & 6\\
$\T_2$ & $(0,10.76)$ & 262 & 33 & 13\\
        & $(9.50,10.76)$ & 58 & 9 & 3\\
\bottomrule
\end{tabular}
\end{center}

The statistics are sensitive to missing levels and to how we unfold the spectrum. For example, the mean ratio of the smaller to the larger of two consecutive spacings~\cite{Atas} is $0.633$ in $\T_1$ and $0.458$ in $\T_2$, compared with $0.53$ in the GOE. Retaining the oscillatory part of the vacuum density changes the two means to $0.716$ and $0.492$.

To check that the small splittings are resolved, we removed the dimensions of the nearby levels and their couplings to the light external operators. We then solved for the missing data with the rest of the spectrum fixed, treating adjacent gaps together. Of the short spacings in the full spectra we tested all seven in $\T_1$ and 23 in $\T_2$. In every case we recovered the original splitting to within $8\%$.

\appsubsection{Boundary matrix elements}
We take the same boundary condition at the two ends of the strip, $A_1^0$ in $\T_1$ and $A$ in $\T_2$, with $g=0.515396$ and $0.445084$, respectively. To determine $c_{iab}$ we solve crossing with one heavy and three light external operators. The unknown couplings enter linearly. We can compute the same matrix element a second time by interchanging which of $a,b$ is external and which is exchanged.

For unit-normalized fields the prediction for the mean square is $V_{iab}=C_0(P_i,P_a,P_b)/g^2$, where $P_a^2=h_a-(c-1)/24$ and $C_0$ is the universal function of Refs.~\cite{Czero,Numasawa}. We take the four lightest nontrivial boundary primaries as probes and average over pairs of heavy primaries with $12\leq h_a<h_b<26$. The 29 heavy states in $\T_1$ and 35 in $\T_2$ give 1624 and 2380 matrix elements, respectively. We find
\begin{equation}
 \left\langle \frac{|c_{iab}|^2}{V_{iab}}\right\rangle
 =\begin{cases}
 1.015 & \text{in }\T_1,\\
 1.013 & \text{in }\T_2 .
 \end{cases}
 \label{eq:ETH}
\end{equation}
In Eq.~\eqref{eq:ETH} we include the zeros required by the $\Z_2$ symmetry in $\T_1$, which account for half the entries.

To study fluctuations we restrict to symmetry-allowed entries. Reflection makes each entry real or purely imaginary. We strip off the phase and divide by $\sqrt{2V_{iab}}$ in $\T_1$ and $\sqrt{V_{iab}}$ in $\T_2$. The factor of two compensates for the omitted zeros. For the resulting real variable $x$ we find $\langle x^4\rangle/\langle x^2\rangle^2=2.01$ and $2.87$, respectively. Omitting one heavy state at a time gives ranges $1.98$--$2.04$ and $2.81$--$2.91$.

\appsubsection{Counting boundaries}
For each pair of boundary conditions $a,b$ we equate the two ways of computing the annulus partition function~\cite{Cardy,Collier},
\begin{equation}
 \sum_h n_h^{ab}\chi_h(\tau)
 = g_a g_b\!\!\sum_{\Phi:J_\Phi=0}
 (B^a_{\Phi0})^* B^b_{\Phi0}\,\chi_{\Delta_\Phi/2}(-1/\tau).
\end{equation}
Here $n_h^{ab}$ counts primaries of weight $h$ on the $ab$ strip. On the right each bulk scalar contributes the product of its overlaps with the two boundaries. Thus the same overlaps must reproduce many different spectra with integer multiplicities.

We find 45, 49, 140, 77 and 73 candidate elementary boundary conditions in $\T_1,\ldots,\T_5$, respectively. Consider the last two counts. In $\T_5$ the $\Z_2$ fixes 27 boundaries and interchanges the members of 23 pairs. Upon gauging, each fixed boundary splits in two and each pair gives a single boundary. This accounts for all $2\times27+23=77$ boundaries of $\T_4$.

For all $17\,834$ annuli we compared the two reduced traces at 353 points. In two separate fits they agreed to within $1.32\times10^{-7}$ throughout. Assuming the fitted intervals for the overlaps and complete scalar spectra through $\Delta=5.2$, we can exclude a second vacuum on the $aa$ strip directly for 261 boundaries and by symmetry for the rest. We have yet to check all sewing constraints. In particular, for some heavier boundaries the disk fits deteriorate as we raise the truncation order.

To look for missing boundaries, we ask whether one more boundary could satisfy the annulus equations with all the others. The test assumes the reference boundary data, intervals for scalar dimensions extending in some cases to $\Delta=5.2$, integral multiplicities and bounds on the number of relevant operators on the new boundary. The five ranges in Figure~\ref{fig:count} end at $G_i=0.886,1,1.250,0.696,0.816$ and contain 10, 18, 28, 10 and 12 boundaries, respectively. We fit $N_i(G)$ to $K(c_i-1)G^2$ by integrating the squared difference over $0<G<G_i$. We give $\T_4$ and $\T_5$ half weight each since they have the same $c$.

%% file: scalars-v2.tex
\begin{table}[h!]
\caption{\label{tab:bulk}Scaling dimensions in $\T_1,\ldots,\T_5$ predicted by the bootstrap and subsequently measured by TNR. We give all relevant scalars and the lightest Virasoro primaries of spins one and two. Superscripts denote the proposed $\Z_2$ charge or $\mathrm{SO}(3)_7$ sector. We identify the spinning primaries by ordering all levels, including descendants, at fixed spin and, when available, $\Z_2$ charge. The rms differences refer to the scalars alone. Since $\T_4$ and $\T_5$ share eight even scalars, the 65 comparisons use 57 distinct lattice measurements. They also share the spin-two measurement. The last row gives the smallest boundary $g$-function we found. The last digits are sensitive to truncation.}
\centering\fontsize{8.5}{10.1}\selectfont
\setlength{\tabcolsep}{2.6pt}
\newcommand{\tnr}[1]{\textcolor{sea}{$#1$}}
\newcommand{\pair}[1]{\multicolumn{2}{c}{$#1$}}
\begin{tabular*}{\textwidth}{@{\extracolsep{\fill}}r*{5}{cc}@{}}
\toprule
 &\pair{\T_1}&\pair{\T_2}&\pair{\T_3}&\pair{\T_4}&\pair{\T_5}\\
\cmidrule(lr){2-3}\cmidrule(lr){4-5}\cmidrule(lr){6-7}\cmidrule(lr){8-9}\cmidrule(lr){10-11}
$i$ & Bootstrap & TNR & Bootstrap & TNR & Bootstrap & TNR & Bootstrap & TNR & Bootstrap & TNR\\
\midrule
$1$ & $0.089470651^{-}$ & \tnr{0.08946} & $0.0659702$ & \tnr{0.06584} & $0.078077^{N}$ & \tnr{0.07742} & $0.054912^{-}$ & \tnr{0.05493} & $0.089325^{+}$ & \tnr{0.08943} \\
$2$ & $0.129604292^{+}$ & \tnr{0.12958} & $0.1160749$ & \tnr{0.11584} & $0.105416^{M}$ & \tnr{0.10553} & $0.089325^{+}$ & \tnr{0.08943} & $0.100381^{-}$ & \tnr{0.09968} \\
$3$ & $0.211429316^{+}$ & \tnr{0.21130} & $0.1569406$ & \tnr{0.15698} & $0.160819^{L}$ & \tnr{0.16113} & $0.149435^{+}$ & \tnr{0.14901} & $0.149435^{+}$ & \tnr{0.14901} \\
$4$ & $0.226211282^{-}$ & \tnr{0.22619} & $0.2180032$ & \tnr{0.21750} & $0.213454^{N}$ & \tnr{0.21363} & $0.160707^{-}$ & \tnr{0.16067} & $0.212132^{-}$ & \tnr{0.21126} \\
$5$ & $0.859329040^{-}$ & \tnr{0.85971} & $0.2954257$ & \tnr{0.29593} & $0.296951^{M}$ & \tnr{0.29733} & $0.280717^{-}$ & \tnr{0.28132} & $0.285063^{+}$ & \tnr{0.28361} \\
$6$ & $0.917339505^{+}$ & \tnr{0.91706} & $0.7811198$ & \tnr{0.78187} & $0.783758^{N}$ & \tnr{0.78902} & $0.285063^{+}$ & \tnr{0.28361} & $0.779497^{+}$ & \tnr{0.78141} \\
$7$ & $1.023453210^{+}$ & \tnr{1.02376} & $0.8548527$ & \tnr{0.85395} & $0.944422^{L}$ & \tnr{0.94661} & $0.709150^{-}$ & \tnr{0.71320} & $0.892672^{-}$ & \tnr{0.89081} \\
$8$ & $1.212889540^{-}$ & \tnr{1.21397} & $1.0553664$ & \tnr{1.05813} & $0.985408^{M}$ & \tnr{0.98134} & $0.779497^{+}$ & \tnr{0.78141} & $1.054257^{+}$ & \tnr{1.05552} \\
$9$ & $1.338507730^{+}$ & \tnr{1.33965} & $1.1796830$ & \tnr{1.18276} & $1.165620^{1}$ & \tnr{1.16965} & $1.054257^{+}$ & \tnr{1.05552} & $1.120999^{+}$ & \tnr{1.12306} \\
$10$ & $1.458311752^{+}$ & \tnr{1.45897} & $1.1881788$ & \tnr{1.19255} & $1.207705^{N}$ & \tnr{1.21549} & $1.120999^{+}$ & \tnr{1.12306} & $1.258910^{-}$ & \tnr{1.26263} \\
$11$ & $1.692980120^{-}$ & \tnr{1.69507} & $1.3971537$ & \tnr{1.40193} & $1.443994^{L}$ & \tnr{1.44458} & $1.125848^{-}$ & \tnr{1.12869} & $1.427809^{+}$ & \tnr{1.42956} \\
$12$ & & & $1.4656061$ & \tnr{1.47076} & $1.465544^{M}$ & \tnr{1.47516} & $1.217202^{-}$ & \tnr{1.22050} & $1.552375^{+}$ & \tnr{1.55711} \\
$13$ & & & $1.8196708$ & \tnr{1.82314} & $1.826640^{N}$ & \tnr{1.82596} & $1.427809^{+}$ & \tnr{1.42956} & $1.714556^{-}$ & \tnr{1.71482} \\
$14$ & & & & & & & $1.552375^{+}$ & \tnr{1.55711} & & \\
$15$ & & & & & & & $1.757417^{-}$ & \tnr{1.76723} & & \\
\midrule
rms & \multicolumn{2}{c}{0.000833} & \multicolumn{2}{c}{0.002767} & \multicolumn{2}{c}{0.004111} & \multicolumn{2}{c}{0.003360} & \multicolumn{2}{c}{0.002075} \\
$|J|{=}1$ & $1.26821015$ & \tnr{1.26816} & $1.2206623$ & \tnr{1.21965} & $1.265147$ & \tnr{1.26594} & $1.197580$ & \tnr{1.19887} & $1.350292$ & \tnr{1.35186} \\
$|J|{=}2$ & $2.04523465$ & \tnr{2.04491} & $2.0472570$ & \tnr{2.04955} & $2.042551$ & \tnr{2.04664} & $2.060617$ & \tnr{2.06164} & $2.060617$ & \tnr{2.06164} \\
$g_{\min}$ & \pair{0.364440} & \pair{0.201243} & \pair{0.232181} & \pair{0.173207} & \pair{0.244952} \\
\bottomrule
\end{tabular*}
\end{table}

%% file: appendix.tex
\onecolumngrid
\section{Numerical algorithm}
\label{app:algorithm}
\newcommand{\chargeDraw}{[1.08,1.22]}
\newcommand{\firstDraw}{[0.8,1.8]}
\newcommand{\secondDraw}{[2,3.35]}
\newcommand{\thirdDraw}{[h_2+0.08,3.5]}
\newcommand{\extraGap}{3.5}
\newcommand{\meshBottom}{3.55}
\newcommand{\meshTop}{24}
\newcommand{\meshCount}{84}
\newcommand{\momentWeight}{0.82}
\newcommand{\initialLambda}{21}
\newcommand{\initialCount}{42}
\newcommand{\initialRows}{297}
\newcommand{\middleLambda}{27}
\newcommand{\finalLambda}{33}
\newcommand{\finalCount}{62}
\newcommand{\finalRows}{459}

\appsubsection{Overview}

How can we tell whether an approximate solution of a finite set of crossing equations describes a CFT? There are two rather different tests. We can increase the number of equations and ask whether the light data remain stable. We can also use the solution to predict observables which satisfy consistency conditions on an entirely different surface.

Table~\ref{tab:bootstrap} summarizes how we use both tests. We first solve crossing on a single boundary, allowing the central charge to vary along with the dimensions and structure constants. We then reconstruct the bulk using the disk and annulus. At this point we can already compute the torus partition function and bulk four-point functions on the sphere. We test modular invariance and crossing symmetry before including these equations in a joint fit.

\begin{table}[htb]
\centering\small
\setlength{\tabcolsep}{4pt}
\renewcommand{\arraystretch}{1.13}
\begin{tabular*}{\linewidth}{@{\extracolsep{\fill}}clcl@{}}
\toprule
Stage & Geometry & Observable & Data determined or tested \\
\midrule
I & Disk & \(\langle\phi\phi\phi\phi\rangle\) & \(c\), boundary spectrum and OPE coefficients \\
\midrule
II & Disk & \(\langle\Phi\phi\phi\rangle\) & Bulk spectrum and ratios of \(B^A_{\Phi p}\) \\
II & Disk & \(\langle\Phi\Phi\phi\rangle\) & Normalization of \(B^A_{\Phi p}\) and bulk OPE coefficients \\
II & Annulus & \(Z_{AB}\) & Products of scalar overlaps on boundaries \(A\) and \(B\) \\
\midrule
III & Torus & \(Z(\tau,\bar\tau)\) & Bulk spectrum and multiplicities \\
III & Sphere & \(\langle\Phi\Phi\Phi\Phi\rangle\) & Bulk spectrum and OPE coefficients \\
\bottomrule
\end{tabular*}
\caption{From boundary crossing to bulk CFT data.
We write \(\phi\) for a boundary primary and \(\Phi\) for a bulk primary.
The insertions need not be identical. On boundary \(A\), \(B^A_{\Phi p}\) couples \(\Phi\) to
\(\phi_p\). The overlap with a bulk scalar is \(g_A B^A_{\Phi 0}\),
where \(\phi_0=\mathbf{1}\) and \(g_A\) is the vacuum overlap.}
\label{tab:bootstrap}
\end{table}

All the bootstrap equations we solve numerically are truncated~\cite{Gliozzi,Gliozzi:2015qsa,Niarchos:2023lot}. We fit the CFT data by minimizing the residuals of the truncated equations~\cite{Li:2017ukc,BFLT,Laio}. A recurring issue is how to account for the collective contribution of heavy operators without having to resolve them individually. We describe below how we do this in a typical search. The details varied from one search to another. AI models designed and adapted the searches and carried out most of the numerical work.

\appsubsection{Searching for boundary spectra}
\label{sec:discovery}

Why start with a boundary? Four-point functions on a line depend on a single cross-ratio and there is no spin to assign to each exchanged operator. Moreover, a judicious choice of boundary condition can make the light spectrum considerably sparser. For example, the \(SU(3)_1\) WZW model has bulk scalars of dimension \(\Delta=2/3\). On the strip with the identity Cardy boundary at both ends, only the vacuum representation of the current algebra occurs. Thus there are no boundary primaries with \(0<h<1\)~\cite[Sec.~4.2]{Collier}. For a complementary approach to finding boundaries using string field theory see Refs.~\cite{OSFTBoundaryState,OSFTIsing,OSFTWZW}.

We choose Hermitian boundary primaries of weights \(h_i\)
with \(\langle\phi_i(x)\phi_j(0)\rangle=\delta_{ij}|x|^{-2h_i}\).
Place \(\phi_i,\phi_j,\phi_k,\phi_l\) at \(\infty,1,z,0\), respectively,
with \(0<z<1\). Equating the two operator product expansion (OPE)
channels gives~\cite{Lewellen}
\begin{equation}
 \sum_p c_{ijp}c_{klp}\,\mathcal F_p^{ijkl}(z)
 =\sum_p c_{lip}c_{jkp}\,\mathcal F_p^{lijk}(1-z).
 \label{eq:algorithm-cross}
\end{equation}
Here \(c_{ijp}\) is the ordered boundary OPE coefficient, and
\(\mathcal F_p^{ijkl}\) is the chiral Virasoro block for exchange
of the primary \(p\) and its descendants. The sum includes the
identity, with \(h_0=0\) and \(c_{ij0}=\delta_{ij}\). For Hermitian fields
\(c_{ijk}=c_{jki}=c_{kji}^*\). The blocks
depend on \(c\) even for identity exchange~\cite{ZamRec,CCY}.

Let us illustrate the search with three external primaries \(\phi_1,\phi_2,\phi_3\), all even under reflection. Up to cyclic permutations and reversal we have 21 four-point functions. We expand the difference of the two sides of Eq.~\eqref{eq:algorithm-cross} about \(z=1/2\) through order \(\Lambda\). We refer to the resulting Taylor coefficients as crossing residuals. There are 21 real constraints at each odd order and six at each even order, including zero. For odd \(\Lambda\) this gives \(27(\Lambda+1)/2\) constraints. A typical search proceeds as follows.

\paragraph{\textnormal{1. Randomly sample the central charge and light spectrum.}}
In each trial we draw \(c\) and the three external weights, for example from
\[
 c\in\chargeDraw,\qquad h_1\in\firstDraw,\qquad
 h_2\in\secondDraw,\qquad h_3\in\thirdDraw .
\]
We require every other nonidentity primary to have \(h\geq\extraGap\),
regardless of parity.

\paragraph{\textnormal{2. Initialize the light OPE coefficients.}}
Even if we knew \(c,h_1,h_2,h_3\), we would still have to solve a nonlinear problem for the ten light structure constants \(c_{ijk}\) with \(1\leq i\leq j\leq k\leq3\). To get a useful starting point, we temporarily replace this problem by a convex one. Let \(t\) denote the vector of the ten structure constants.

\begin{itemize}
 \setlength{\itemsep}{0pt}
 \item The light exchanges in \eqref{eq:algorithm-cross} depend linearly on
 the entries of \(T=tt^{\mathsf T}\). We relax the rank-one constraint
 and allow \(T\) to be any positive semidefinite matrix.
 \item We represent the heavier exchanges on a grid of \(\meshCount\)
 weights between \(\meshBottom\) and \(\meshTop\). At each weight we
 introduce a positive semidefinite matrix of OPE products for each parity.
 \item At \(\Lambda=\initialLambda\) we solve a single convex problem
 over all these matrices, minimizing the weighted sum of squared
 crossing residuals.
\end{itemize}
We take the square roots of the diagonal entries of \(T\) and choose
their signs to make \(tt^{\mathsf T}\) as close as possible to \(T\).
Once we have extracted \(t\), we discard \(T\), the heavy grid and its matrices.

\paragraph{\textnormal{3. Fit the boundary data.}}
We now let \(c\), the three light weights and all ten components of \(t\) vary. We represent the heavy part of the spectrum by 39 primaries, 26 even and 13 odd under reflection. We initialize their weights and OPE coefficients at random and vary them together with the light data. At \(\Lambda=\initialLambda\) we minimize the weighted sum of squared residuals by nonlinear least squares.

\paragraph{\textnormal{4. Check stability.}}
What would happen if we completely changed our description of the heavy spectrum? For each promising solution we keep only the 14 light parameters, including \(c\). We start afresh with 59 randomly chosen heavy primaries and repeat the fit at \(\Lambda=\finalLambda\), again varying all parameters.

\begin{center}
\begin{tabular}{@{}lcc@{}}
\toprule
 & Initial search & Stability check \\
\midrule
\(\Lambda\) & \(\initialLambda\) & \(\finalLambda\) \\
Real constraints & \(\initialRows\) & \(\finalRows\) \\
Nonidentity primaries & \(\initialCount\) & \(\finalCount\) \\
External primaries & 3 & 3 \\
\bottomrule
\end{tabular}
\end{center}

We do not expect individual heavy exchanges to be stable, since each can stand for many primaries. By contrast, after aligning field signs we require the two fits to agree to within \(0.001\) in \(c\), \(0.01\) in each light weight and \(0.05\) in each light structure constant. We also check the residuals at orders \(\Lambda+1\) through \(\Lambda+4\), which did not enter the fit.

\paragraph{\textnormal{5. Select candidates for bulk reconstruction.}}
The simplest signal is that different random starts lead to the same minimum of the crossing error, even though \(c\) was free to vary. Here we weight each normalized residual of order \(m\) by \(\momentWeight^m\) before squaring it.
In 512 trials using steps~1 through~4 alone, 23 matched the light data
of a candidate boundary near \(c=1.117525\) and 62 matched a boundary
of the charge conjugation orbifold of the five-state parafermion theory
at \(c=8/7\).

There is a second way in which a special value of \(c\) can emerge. At finite \(\Lambda\) we sometimes find a continuous family of approximate solutions with small crossing error. We follow the family by taking small steps in the direction least constrained by the linearized crossing equations and minimizing the error at each fixed displacement. A turning point of \(c\) along the family can single out a candidate even when the error has no local minimum there.

For example, one branch associated with the parafermion orbifold had a minimum of \(c\) near \(8/7\) at all three orders \(\Lambda=\initialLambda,\middleLambda,\finalLambda\). On the branch near \(\T_1\) we found a turning point only at \(\Lambda=\initialLambda\). At the two higher orders \(c\) varied monotonically, but the crossing error still had a local minimum near \(c=1.117525\).

\subsubsection*{The central charge histogram in Fig.~\ref{fig:discovery}}

How reproducibly does the search pick out the same central charges? For Figure~\ref{fig:discovery} we performed a separate search for a reflection-invariant boundary with no nontrivial relevant operators. We imposed no internal symmetry and used no bulk data.

We ran 32 independent batches of 4096 fits. We sampled the initial value of \(\log_{10}(c-1)\) uniformly on \([-2,0]\) and allowed \(c\) to vary over \([1.005,2]\). We started with the six inequivalent four-point functions of the two lightest boundary primaries, both even under reflection. In each batch we retained 64 distinct pairs of external weights, giving priority to the smallest crossing residuals.

We then promoted the lightest remaining exchange to a third reflection-even external field. This increased the number of four-point functions from six to 21. We refit all parameters, keeping 49 nonidentity exchanges and Taylor coefficients through order 23 at \(z=1/2\). We required the root mean square of the normalized residuals to be below \(10^{-6}\) and the change in \(c\) between the last two truncations to be below \(10^{-4}\). We discarded fits in which \(c\) or an external weight reached a bound.

Of the 2048 fits with three external fields, 678 passed these tests. Figure~\ref{fig:discovery} shows the 571 with \(1.11\leq c<1.205\), in bins of width \(10^{-4}\). Since several fits in the same batch can contribute to one bin, we also counted how many batches gave at least one fit in a narrower interval of width \(2\times10^{-5}\) around each labeled peak.

\begin{center}
\begin{tabular}{@{}lcccccc@{}}
\toprule
Peak & \(\T_1\) & \(8/7\) & \(\T_2\) & \(81/70\) & \(\T_3\) & \(\T_4,\T_5\) \\
\midrule
Fits in histogram bin & 55 & 48 & 25 & 14 & 35 & 19 \\
Batches out of 32 & 32 & 31 & 19 & 12 & 29 & 15 \\
\bottomrule
\end{tabular}
\end{center}
In particular, every one of the 32 batches found the central charge of \(\T_1\). On the other hand, the central charge alone need not identify the bulk theory, as the example of \(\T_4\) and \(\T_5\) illustrates.

\appsubsection{From boundary data to bulk primaries}
\label{sec:bulk-reconstruction}

Suppose we have found a promising solution of boundary crossing. We now know \(c\), the boundary weights \(h_p\) and the ordered structure constants \(c_{ijp}\) to some accuracy. How can we infer even the dimension of a bulk operator from these data? The key observation is that a bulk operator must admit a consistent expansion in boundary operators. We use two sewing equations on the disk and the annulus partition function~\cite{Cardy:1984bb,CardyLewellen,Lewellen,RunkelD}.

\paragraph{\textnormal{1. Disk with one bulk and two boundary fields.}}
In \(\langle\Phi\phi_i\phi_j\rangle_A\), place \(\Phi\) at the center
of the unit disk and \(\phi_i,\phi_j\) at angles \(\theta/2,-\theta/2\).
Equating the boundary OPEs along the two arcs
gives~\cite[Eq.~(2.19)]{Jafferis}
\begin{equation}
 \sum_p B^A_{\Phi p}
 \left[c_{ijp}\mathcal V_p^{ij}(\theta)
       -(-1)^J c_{jip}\mathcal V_p^{ji}(2\pi-\theta)\right]=0 .
 \label{eq:bulk-probe}
\end{equation}
The Virasoro block for \(\phi_p\) and its descendants is normalized by
\(\mathcal V_p^{ij}(\theta)\sim\theta^{h_p-h_i-h_j}\) as \(\theta\to0^+\).
The factor \((-1)^J\) comes from rotating the disk by \(\pi\), where \(J\)
is the spin of \(\Phi\). Once we specify the dimension and spin of \(\Phi\), the only unknowns are the bulk-to-boundary coefficients \(B^A_{\Phi p}\), which enter linearly. We can thus look for values of the dimension for which these equations have a nonzero solution. We explain below how to do this in practice.

\paragraph{\textnormal{2. Disk with two bulk fields and one boundary field.}}
In \(\langle\Phi_1\Phi_2\phi_k\rangle_A\), we can fuse the two bulk
fields or bring each to the boundary. Equating the two expansions
gives~\cite[Eq.~(2.23)]{Jafferis}
\begin{equation}
 \sum_{\Phi} C_{12\Phi}\,B^A_{\Phi k}\,\mathcal W^{\rm bulk}_{\Phi}
 =
 \sum_{p,q} B^A_{\Phi_1p}B^A_{\Phi_2q}\,c_{pqk}\,
              \mathcal W^{\rm bdy}_{pq}.
 \label{eq:bulk-two}
\end{equation}
Here \(C_{12\Phi}\) is the coefficient of \(\Phi\) in the OPE of
\(\Phi_1\) and \(\Phi_2\), and \(\mathcal W^{\rm bulk}_{\Phi}\) and
\(\mathcal W^{\rm bdy}_{pq}\) are the bulk and boundary channel blocks.
For identical bulk fields we set \(k=0\)~\cite{LRV,Hu:2025yrs,Li:2026ztf} and use \(C_{11\mathbf 1}=1\)
to fix the normalization of the bulk-to-boundary couplings.
We then solve linearly for \(C_{12\Phi}\). Taking \(k\ne0\) also probes
bulk fields with \(B^A_{\Phi 0}=0\).
For example, numbering the bulk scalars of \(\T_1\) as in Table~\ref{tab:bulk},
we find \(|C_{112}|=0.43955731\) and \(|C_{113}|=0.97493584\).

\paragraph{\textnormal{3. Annulus.}}
For the same boundary \(A\) at both ends of the strip, open-closed
duality gives~\cite{Cardy,Collier}
\begin{equation}
 Z_{AA}
 =\sum_h n_h^{AA}\chi_h(q)
 =g_A^2\sum_{\Phi:\,J_\Phi=0}
        |B^A_{\Phi 0}|^2\chi_{\Delta_\Phi/2}(\tilde q),
 \qquad q=e^{-2\pi t},\quad \tilde q=e^{-2\pi/t}.
 \label{eq:bulk-annulus}
\end{equation}
Here \(t\) is the Euclidean time period divided by twice the strip
width, \(\chi_h\) is the Virasoro character and \(n_h^{AA}\) counts
boundary primaries of weight \(h\). The closed channel sums over bulk
scalars of dimension \(\Delta_\Phi\), including the identity with
\(B^A_{\mathbf 1\,0}=1\). The vacuum overlap is \(g_A\).

\subsubsection*{Extracting the bulk spectrum from the disk}
\label{sec:bulk-probes}

Let us return to Eq.~\eqref{eq:bulk-probe}. In principle this one equation, applied to all pairs of boundary primaries, already allows us to look for bulk operators of any spin. In particular we need no bulk structure constants to test the resulting spectrum for modular invariance.

\paragraph{\textnormal{1. Choose a trial dimension and spin.}}
The trial bulk dimension \(\Delta\) and spin \(J\) fix the two
chiral weights \((\Delta\pm J)/2\) in the blocks. Let
\(M_{(ijm),p}(\Delta,J)\) be the \(m\)th angular derivative of the
bracket in \eqref{eq:bulk-probe} at \(\theta=\pi\). Each row is
linear in the same unknowns \(B^A_{\Phi p}\). For three boundary
fields we include all six pairs \(11,12,13,22,23,33\).

\paragraph{\textnormal{2. Find a nonzero solution.}}
The zero vector solves \eqref{eq:bulk-probe} for every \(\Delta\).
We seek dimensions for which a nonzero vector of allowed couplings
also solves the equations. For a square crossing matrix this is
equivalent to \(\det M(\Delta,J)=0\). In practice the matrix is
generally rectangular, and truncation can lift an exact zero.
We therefore fix the overall scale of the couplings and minimize
the crossing residual.

For a scalar with nonzero one-point coefficient \(B^A_{\Phi 0}\),
we divide by it and solve for the ratios by least squares,
\begin{equation}
 \sum_{p\ne0} M_{(ijm),p}(\Delta,0)\,
       \frac{B^A_{\Phi p}}{B^A_{\Phi 0}}
   =-M_{(ijm),0}(\Delta,0).
 \label{eq:bulk-ratios}
\end{equation}
Since \(c_{ij0}=\delta_{ij}\), the right hand side vanishes for \(i\ne j\).

If \(B^A_{\Phi 0}=0\), as required for \(J\ne0\), we collect the
couplings to a few light boundary primaries in a vector \(v\).
For each \(v\) we eliminate the higher couplings by least squares.
Let \(M_{\rm eff}(\Delta,J)\) be the resulting matrix acting on \(v\).
The minimum residual is its smallest singular value,
\[
 \min_{\|v\|_2=1}\|M_{\rm eff}(\Delta,J)v\|_2
 =\sigma_{\min}\!\left(M_{\rm eff}(\Delta,J)\right).
\]
The corresponding right singular vector gives the relative light couplings.

\paragraph{\textnormal{3. Scan the bulk dimension.}}
At fixed spin \(J\) we scan \(\Delta\geq |J|\) for local minima
of the smallest singular value when \(B^A_{\Phi 0}=0\), or of the
least squares residual in \eqref{eq:bulk-ratios} otherwise.
Each minimum gives a candidate bulk dimension.
We check that the dimensions and coupling ratios persist as we vary the
external fields, the boundary spectrum cutoff and the derivative order.

\appsubsection{Consistency checks and refinement}
\label{sec:checks}

We are now in a position to test the reconstruction on surfaces without a boundary. Modular invariance tests the spectrum, including spins and multiplicities. Crossing on the sphere also tests the structure constants. Let us give an example of each check before describing how we use the same equations to improve the precision.

\paragraph{\textnormal{1. Modular invariance on the torus.}}
Given \(c\) and the spectrum with multiplicities, we can compute the
torus partition function at any modulus \(\tau\) with
\(\operatorname{Im}\tau>0\). Exchanging the two cycles gives~\cite{Cardy:1986ie}
\begin{equation}
 Z(\tau)=\sum_\Phi \chi_{h_\Phi}(q)\,
       \overline{\chi_{\bar h_\Phi}(q)}
       =Z(-1/\tau),\qquad q=e^{2\pi i\tau}.
 \label{eq:torus}
\end{equation}
We suppress the dependence on \(\bar\tau\).

For \(\T_1\) we kept the vacuum and 96 nonidentity primaries with \(\Delta<5.75\) obtained from the disk. Without adjusting any of these data, we evaluated the two sides of Eq.~\eqref{eq:torus} at eight points near \(\tau=i\). The largest relative discrepancy \(\left|1-Z(-1/\tau)/Z(\tau)\right|\) was \(8.0\times10^{-12}\). Four of the points had nonzero real part, so the comparison also tested the spin assignments.

\paragraph{\textnormal{2. Crossing on the sphere.}}
The bulk OPE coefficients enter the four-point function of bulk
scalars \(\Phi_1,\ldots,\Phi_4\) at \(\infty,1,z,0\).
Equating the two OPE channels gives~\cite{BPZ}
\begin{equation}
 \sum_\Phi C_{12\Phi} C_{34\Phi}\,
       \mathcal G^{1234}_\Phi(z,\bar z)
 =
 \sum_\Phi C_{23\Phi} C_{41\Phi}\,
       \mathcal G^{4123}_\Phi(1-z,1-\bar z).
 \label{eq:sphere}
\end{equation}
Here \(z\) is the complex cross ratio. Each \(\mathcal G_\Phi\) is
the product of left and right Virasoro blocks in the indicated
ordering, including the external coordinate factors. We use a real
orthonormal basis and sum over all exchanged primaries, including
those with spin.

In \(\T_2\) we can determine the 455 structure constants among the thirteen relevant scalars in two ways. Keeping the scalar dimensions fixed, we solve the disk equations using eight boundary conditions. We then compare with a separate determination from crossing on the sphere. Once we align the signs of the fields, all 455 structure constants agree in sign. The median absolute difference is \(6.4\times10^{-5}\). The largest discrepancy, \(0.093\), occurs for the self-coupling of the heaviest relevant scalar.

\paragraph{\textnormal{3. Joint fit.}}
Having tested the reconstruction, we can improve the precision by minimizing the disk, annulus, torus and sphere residuals simultaneously. Varying a single scalar dimension, for example, changes the characters on the annulus and torus as well as the Virasoro blocks on the disk and sphere. Similarly, a single bulk structure constant enters both the disk and sphere equations. Once we include an equation in the fit, it ceases to be an independent check. We therefore repeat the fit at several truncation orders and compare the light data. The subsequent comparison with the lattice, described in Appendix~\ref{app:results}, provides a further test.

\paragraph{\textnormal{4. Changing the boundary condition.}}
Finally, we can ask whether we would have found the same bulk theory had we started with a different boundary condition. We find additional boundaries by solving crossing for boundary-changing operators. The bulk-to-boundary OPE coefficients depend on the boundary condition and may even vanish for some bulk operators. However, whenever we detect the same bulk operator on two boundaries, we should recover the same dimension and spin. For example, in \(\T_6\) two boundary conditions give values of \(c\) differing by \(4\times10^{-10}\) and agree on 129 levels through \(\Delta=5.75\). Two additional scalar signals remain unresolved on the second boundary~\cite{Supplement}.